\documentclass[preprint,tightenlines,preprintnumbers,amsmath,amssymb,floats]{revtex4}
\usepackage{blindtext}
\usepackage{graphicx}
\usepackage[english]{babel}
\usepackage{amsmath}
\usepackage{bm}
\usepackage{amssymb}
\usepackage{color}
\usepackage{booktabs}
\DeclareMathOperator{\sech}{sech}

\usepackage{amsmath,amssymb,bm,booktabs,graphicx,xcolor,microtype,hyperref}
\usepackage[font=small,labelfont=bf]{caption}
\hypersetup{colorlinks=true,linkcolor=blue!55!black,citecolor=blue!55!black,urlcolor=blue!55!black}
\graphicspath{{./}}
\newcommand{\dd}{\mathrm{d}}

\newcommand{\be}{\begin{eqnarray}}
\newcommand{\ee}{\end{eqnarray}}
\usepackage[toc,page]{appendix}

\AtBeginDocument{\pdfpagewidth=8.5in \pdfpageheight=11in}
\begin{document}
\title{The Bose Metal - A Quantum Critical Phase}
\author{Alex Levchenko$^1$, Haiwen Liu$^{2,3}$, and Chandra Varma$^{4,5}$}
\affiliation{$^1$ Department of Physics, University of Wisconsin-Madison, Madison, Wisconsin 53706, USA}
\affiliation{$^2$ Center for Advanced Quantum Studies, Department of Physics, Beijing Normal University, Beijing 100875, China}
\affiliation{$^3$ Faculty of Arts and Sciences, Beijing Normal University, Zhuhai 519085, People's Republic of China}
\affiliation{$^4$ Physics Department, University of California, Berkeley, CA. 94704}
\affiliation{$^5$ Physics Department, University of California, Riverside, CA. 92521}

\date{November 2026}

\begin{abstract}
The Bose metal, a phase with $h/2e$ flux quantization but with zero superfluid stiffness, occurs between the superconducting and the insulating phases at  low temperatures  in a variety of two-dimensional compounds as a function of disorder or magnetic field.  It has a temperature independent electrical conductivity much larger than that of its normal state, zero observed Hall, and as discovered recently a zero Nernst effect but a finite thermopower. We show that these are properties of a critical phase of a generalized quantum xy model in which the fluctuations have the Planckian $F(\omega/T)$ form. Such fluctuations exist only in a quantum-critical regime of the model in the pure limit but persist over a region of parameters in the presence of quenched disorder. Fermions and vortices are frozen in such a phase and  the current carriers and fluctuations are due to a form of  instantons, which have been called warps.  A renormalization group analysis of the model with disorder gives the conditions for such a realization. The properties mentioned above of this phase  are calculated and a few more are predicted; among them are a thermopower $\propto T \ln(\omega_c/T)$ which is independent of the current relaxation rate and a Lorenz ratio $1/4$ of the Sommerfeld value.
\end{abstract}
\maketitle

\section{Introduction}
A deep unsolved problem of long-standing is whether  only the superfluid and crystalline states exist for bosons in the limit $T \to 0$, or whether there is also a normal fluid phase due to quantum fluctuations between them. For fermions, the same problem is whether in between the superconducting and the insulating phases \cite{LinNelsonGoldman2015} a metallic state exists.
Although this question has been answered affirmatively by experiments \cite{Ephron1996,MasonKapitulnik1999,Yang2019,Qiu2026,Bottcher2018} in two-dimensions where a metallic phase with unusual properties has been discovered, there are no calculations of its properties nor indeed plausible theoretical ideas for it as explained in a review article \cite{KKS}. 

Goldman and collaborators \cite{Haviland1989,Jaeger1989} discovered the superconductor to insulator transition in thin films of In as the thickness was reduced and the normal state resistance increased across the quantum of resistance for pairs, $R_N \approx R_Q = h/4e^2$. This was followed by a series of experiments \cite{HebardPaalanen1990,YazdaniKapitulnik1995,LinNelsonGoldman2015,Reyren2007,Caviglia2008} in different compounds with different sources of disorder and geometry as measured by the normal state resistance and for a fixed $R_N$ by increasing an applied magnetic field. The metallic phase in between the superconductor and the insulator was identified by Kapitulnik and collaborators \cite{Ephron1996,MasonKapitulnik1999,BreznayKapitulnik2017}, who found a nearly temperature independent high conductivity and a zero Hall effect over a substantial low temperature region. This is now observed by several groups \cite{Sacepe2020}. Also important are experiments which found that despite the very high conductivity, there is no evidence in the range of low frequency to GHz optical conductivity \cite{WangArmitage2018} of cyclotron resonance or Landau levels. The observation of magneto-resistivity oscillations with $h/2e$ flux period in perforated samples \cite{Yang2019,Qiu2026} established firmly that the carriers in the metallic state carry charge $2e$. So the designation of such  a state as a Bose metal is quite appropriate. 

We are guided towards  a theory of the Bose metal by the variety of experiments cited above and  by recent experiments \cite{Yang2019,Qiu2026}, in which it is shown that neither fermions nor vortices  are involved in the transport properties of the Bose metal. This and the flux quantum $h/2e$ suggest investigations of fluctuations in a quantum xy model in which one of the phases discovered has confined vortices and the fermions have a gap because the superconducting amplitude is finite. This model has been solved by renormalization group \cite{AjiVarma2007,HouVarma2016} at the level that Kosterlitz and Thouless \cite{KosterlitzThouless1973} solved the classical xy model, as well as by detailed quantum Monte-Carlo (QMC) calculations \cite{ZhuChenVarma2015,ZhuHouVarma2016}. The properties in one of the phases are determined by quantized topological excitations, termed warps, which proliferate in imaginary time, and have the requisite scale-invariance only near a critical line in the space of parameters. It remained to be shown how this line may extend over a region of parameters so that one gets a critical phase or at least nearly critical in the region of measurements. This is the first purpose of this paper. The second is to calculate its observable properties.

Soon after the observation of the direct superconductor to insulator transitions, elegant duality ideas were proposed which transformed the pure quantum xy model to a model of quantum-vortices in 2+1 dimensions so that it was a model of vortices which could either be confined or proliferate and equivalently to a Maxwell electrodynamic model in 2+1 dimensions \cite{FisherLee1989,FisherGrinsteinGirvin1990,Fisher1990}. It was noted that the proliferating vortices would organize to a crystal and thus to an insulating state of charge $2e$. Disorder was not explicitly part of the transformation but it was argued quite reasonably that the proliferating model could localize by vortex pinning. Ideas based on duality have been developed further \cite{DasDoniach1999,Galitski2005,MulliganRaghu2016}.
The conductivity at nonzero temperature near the superfluid-insulator quantum critical point in two dimensions was calculated by Damle and Sachdev \cite{DamleSachdev1997}.
The generalized model such as what we have investigated  was studied in various ways \cite{Chakravarty1986,Fisher1986,Chakravarty1988} but no answers related to our solution \cite{AjiVarma2007,Aji-V-qcf3,HouVarma2016,ZhuChenVarma2015} nor to the experiments which we have mentioned above were obtained. 
In this paper, we first recapitulate the solution of the  generalized quantum xy model for superconducting phase fluctuations. We then consider the effect of disorder on this model and obtain the correlation functions and calculate its properties of relevance to the experiments. 

\section{The pure generalized quantum xy model} 

The model considers fixed magnitude amplitude with fluctuations of the phase variable as is appropriate in two spatial dimensions. The kinetic and potential energies of the action and the coupling to other degrees of freedom are given by the action,
\be
\label{action1}
S &=& S_0 + S_1 \\
S_0 &=&-K_0 \sum_{\langle {\bf x, x}' \rangle} \int_0^{\beta} d \tau \cos(\theta_{{\bf x}, \tau} - \theta_{{\bf x}', \tau}) 
 + \frac{1}{2E_{c}} \sum_{{\bf x}} \int_0^\beta d \tau \left( \frac{d \theta_{{\bf x}}}{d\tau}\right)^2. \\
 S_1 &=&  \frac{\alpha}{4 \pi^2}  \sum_{\omega_n, {\bf q}} |\omega_n| q^2 |\theta({\bf q}, \omega_n)|^2.
 \ee
$S_0$ is the ordinary quantum xy-model whose properties are well known \cite{Doniach1981,FisherGrinsteinGirvin1990}.  $K_0$ is the Josephson coupling energy and $E_c$ is the charging energy. We append to it $S_1(\omega_n, {\bf q})$, as has often been done before \cite{Chakravarty1986,Fisher1986,Chakravarty1988}. (We write it in boson Matsubara frequency and momentum space, since it is more economical to express it in these variables. For its expression in imaginary time $\tau$ and 2d space ${\bf x}$, see for example \cite{ZhuChenVarma2015}.) The coupling of the form $S_1$ for an xy oscillator was introduced by Caldeira and Leggett \cite{CaldeiraLeggett1983} for a quantum-rotor coupled to a bath. As explained earlier \cite{AjiVarma2009,Varma2016RPP} we regard it more generally as coming from the coupling of the current fluctuations which are proportional to $\nabla \theta$  to currents of other sources, previously  Fermions. Here we consider it more generally for any fluctuations which carry current. As described earlier, integration over such fluctuations amounts to integrating over their current current correlation functions whose real part in the limit $q \to 0$ and small $\omega_n$ is $\sigma  |\omega_n|$, where $\sigma$ is the dc conductivity.  We define a dimensionless conductivity $\alpha \equiv \sigma R_Q$, where $R_Q=h/(4e^2)$ is the quantum resistance for charge-$2e$ pairs.  The model is not analytic in the limit of small $\alpha$, i.e. very large resistance. The allowed  alternative coupling is to consider instead of $S_1$, a term preserving compactness. In QMC calculations \cite{Sperstad2011,ZhuHouVarma2016} as well as analytically, such a term preserves the properties of $S_0$ alone, so  that it is irrelevant, at least in the pure limit.

The action Eq.~(\ref{action1}) can be transformed to a transparent form using  the procedure due to Villain \cite{Villain1975} on the periodic term in it, integrating over the irrelevant continuum of phase fluctuations, and introducing besides the vortex variables $\rho_v({\bf x}, \tau)$, a form of instantons which have been called warps, $\rho_w({\bf x}, \tau)$. The action is expressed in terms of gradients in discrete link variables,
 \be
\label{eq:m}
m_{{\bf x,x}'}(\tau, \tau') \equiv \theta({\bf x},\tau) - \theta({\bf x}',\tau'). 
\ee
In terms of $m_{{\bf x,x}'}(\tau, \tau')$, and writing for brevity as continuous variables, as usual 
\be
\nabla \times {\bf m}_t ({\bf x},\tau) = \rho_v({\bf x}, \tau) \hat{\bf z},
\ee
and notably \cite{AjiVarma2007}
\be
\frac{\partial {\hat{\nabla}}\cdot {\bf m}_{\ell}({\bf x}, \tau)}{\partial \tau} = \rho_w({\bf x}, \tau).
\ee
The physical effect of a warp, reproduced from Fig.~4 of Ref.~\cite{Aji-V-qcf3}, is sketched in the left part of Fig. (\ref{fig:warps}).

The action of the model (\ref{action1}) in terms of warps and vortices, after Fourier-transforming from the result given in \cite{AjiVarma2007,Aji-V-qcf3}, is
\begin{eqnarray}
\label{topomodel}
S &=& S_v + S_w + S_{vw} + S_{core},\\ 
S_v &=& \frac{J}{2\pi}\sum_{i\ne j}\rho_v({r}_i,\tau_i)\ln\frac{|{r}_i-{r}_j|}{a_c}\rho_v({r}_j,\tau_i) \\ 
S_w &=& \alpha \sum_{i\ne j}\rho_w({r}_i,\tau_i)\ln\frac{|\tau_i-\tau_j|}{\tau_c}\rho_w({r}_i,\tau_j)\\ 
S_{vw} & =&g\sum_{i\ne j}\rho_w({r}_i,\tau_i)\frac{1}{\sqrt{|{r}_i-{r}_j|^2+v^2(\tau_i-\tau_j)^2}}\rho_w({r}_j,\tau_j) \\ 
 S_{core} &=& \sum_{i}E_w |\rho_w({r}_i,\tau_i)|^2+ E_{v}|\rho_v({r}_i,\tau_i)|^2.
\end{eqnarray}
The sum is over all space points and over imaginary time $\tau$ from a lower cut-off $\tau_c$ to $1/(2\pi T)$. Here $J=K_0\tau_c, g = \sqrt{J/E_c}/4\pi,  v^2/c^2 = JE_c$. $E_w$ and $E_v$ are the core-energies of warps and vortices respectively, and $c = a/\tau_c$, $a$ is the lattice constant. Some spatial dimensions have been absorbed in the re-definition of $\rho_v$ and $\rho_w$ \cite{Aji-V-qcf3}.

The first term in (\ref{topomodel}) is the action of the {\it classical} vortices interacting with each other through logarithmic interactions in space but the interactions are local in time. The second term describes the warps interacting logarithmically in time but locally in space. The third term is the action for a (anisotropic) Coulomb field between warps, which if present alone for the isotropic case is known \cite{polyakov} not to cause a transition; its role in the present problem is to provide  the space-time anisotropy to the RG flows, towards vortex or warp dominance through the flows of $g$ and $v$ or equivalently the dynamical critical exponent $z$. The last  term gives short distance core-energy of the warps and vortices. With dimensionless core energies the corresponding fugacities are $y_v\propto e^{-E_v}$ and $y_w\propto e^{-E_w}$, respectively. 

\begin{figure}[!hbtp]
 \begin{center}
 \includegraphics[width= 0.8\columnwidth]{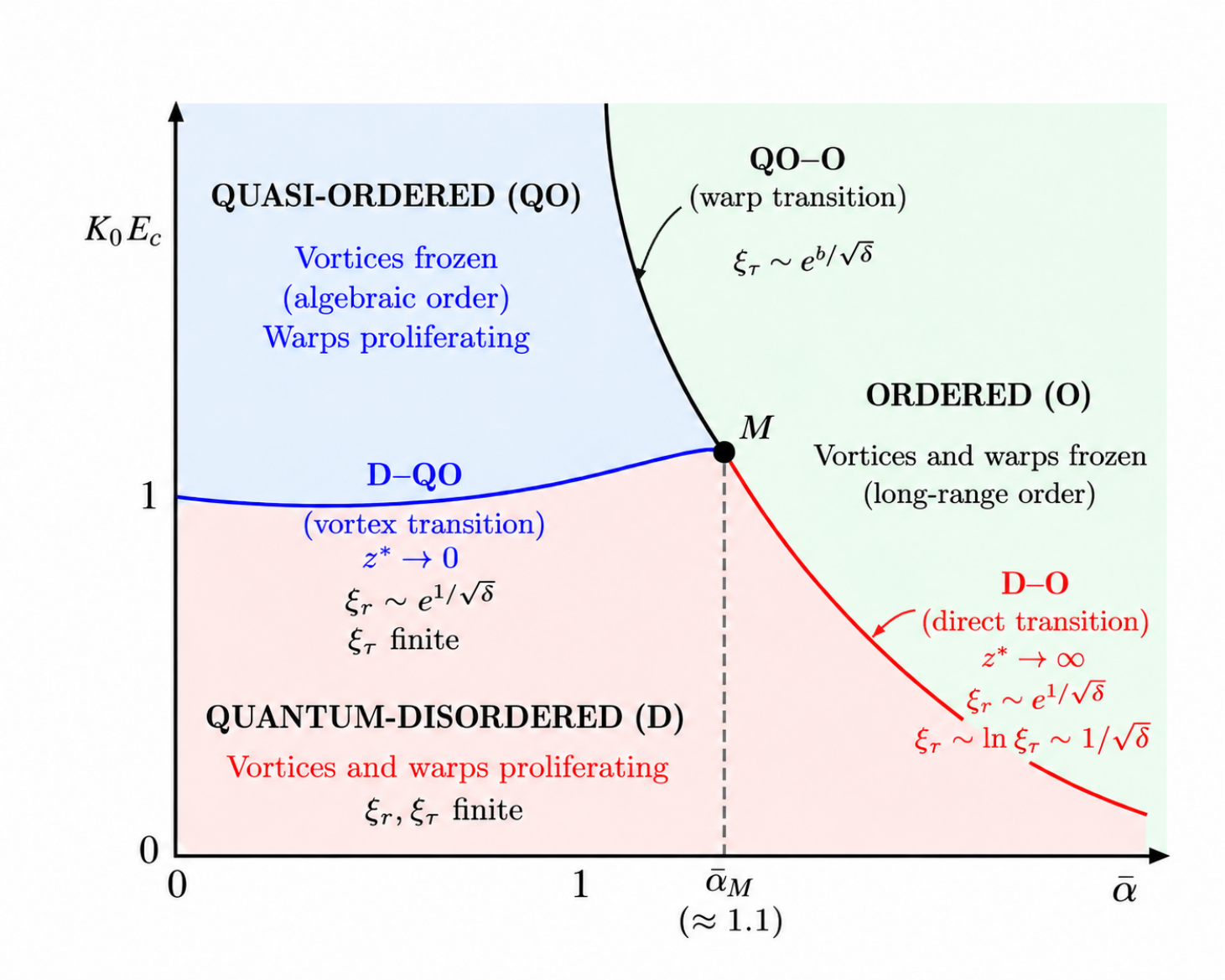} 
 \end{center}
\caption{The figure sketches the phase diagram of the pure quantum xy model coupled with fermions in Refs.~\cite{ZhuChenVarma2015,ZhuHouVarma2016} showing the three phases - (1) O: in which both vortices and warps are frozen (2) D: in which both are proliferating and have only short-range correlations, (3) QO:  in which the vortices are frozen and the warps are proliferating with short-range correlations in time. Near the boundaries between the phases, the relevant correlation lengths diverge with relation between them exhibited in the figure. The axes in this figure are given by the asymptotic ultra-violet values and not the values at the fixed point.}
 \label{Fig:PhDia}
\end{figure}

 The warp and the vortex variables in the first two terms are orthogonal since they are related respectively to the divergence and rotation of a vector field. This makes the problem soluble by a RG calculation \cite{HouVarma2016}.
 In the pure limit, there are three phases, sketched in Fig.~({\ref{Fig:PhDia}}) in parameter space at $T=0$.

\subsection{Reduction to temporal dynamics in the quasi-ordered phase}

We are concerned in this paper with primarily the ``quasi-ordered'' (QO) phase in Fig. (\ref{Fig:PhDia}), including the boundaries of its transition to superconductivity and the insulating phase. In this phase the vortices are bound (and assumed with disorder to be pinned) and spatial correlations $\chi_{SW}(\mathbf r,0)\sim (a/r)^\eta$ have power law correlations of the ordered KT form but the temporal correlations are short-range because they are determined by the proliferation of warps. We will show that as a function of quenched disorder, the quantum-critical region at the boundary to the superconducting region can spread to a critical phase.

At a fixed spatial position the leading
problem is  a one-dimensional logarithmic Coulomb gas in $\tau$, as inherited from the action Eq.~(\ref{topomodel}).
Its temporal correlation time has an essential singularity calculated from the RG as well as by QMC \cite{HouVarma2016,ZhuChenVarma2015}.
\begin{equation}
 \xi_\tau(r)=\tau_c\exp\!\left(\frac{b}{\sqrt{r}}\right),
 \qquad r>0, \quad \omega_c=\tau_c^{-1},
 \label{eq:temp_xi}
\end{equation}
where $r$ measures the local distance from the superconducting boundary.
Because spatial correlations are algebraic throughout this regime,
there is no finite spatial correlation length so that a dynamical critical exponent $z$
can not be defined.  We use a temporal
 RG, with $\mathbf r$ as a parameter in the temporal flow whose statistics
is given by the spatial disorder distribution.

 The relevant action for warps from the action (\ref{topomodel}) is
\begin{equation}
\label{warpaction}
S_w=- \alpha\sum_{i\ne j}\rho_w(\mathbf r_i,\tau_i)
\ln\!\left(\frac{|\tau_i-\tau_j|}{\tau_c}\right)
\rho_w(\mathbf r_i,\tau_j)+ \sum_i E_w |\rho_w(\mathbf r_i,\tau_i)|^2.
\end{equation}
We will denote the quantum number of warps by $s=\pm1$. While (\ref{warpaction}) is sufficient, using it implies that we are in a region of $J/K$ above the value of $O(1)$, as indicated by the phase diagram of Fig. (\ref{Fig:PhDia}).  We have studied the renormalization group flow in the problem with the scale $\ell \equiv \ln(\tau/\tau_c)$. $\alpha(\ell)$ is the dimensionless flowing dc conductivity at scale $\ell$. The bare parameter $\alpha(0)$ set by the ultra-violet scale is proportional to the normal metallic state conductivity $\sigma_N$; the dimensionless parameter $\alpha(0) = R_Q \sigma_N.$
There is no separate spatial-rescaling contribution in this reduced, locally critical warp RG: spatial quasi-order and quenched disorder enter as fixed labels and parameters of the logarithmic time flow.

\subsubsection{Temporal RG in the clean limit}
We define frequency scales
$\omega_\ell=\omega_c e^{-\ell}$. We integrate out the neutral warp--antiwarp
dipoles of separation $\tau_c<\tau<\tau_c e^{d\ell}$ and restore the temporal
cutoff by $\tau'=\tau e^{-d\ell}$, holding $r$ fixed. Apart from the last stipulation, the details are familiar RG following Jos\'e et al. \cite{Jose1977} and reproduced in the supplementary section of Ref. \cite{HouVarma2016}. The familiar dipole-screening
contribution to the logarithmic coupling and rescaling then gives
\be
 \frac{d\alpha}{d\ell} &=& 
  - 2\alpha y_w^2 \\
 \frac{dy_w}{d\ell} 
 &=&(1-\alpha)y_w.
 \label{eq:clean_warp_rg}
\ee
The first term in the beta function for $y_w$ comes from re-scaling.

The fluctuation propagator in the pure limit at criticality, i.e. at the boundary of the QO and the O phase in Fig. (\ref{Fig:PhDia}) is given by
\be
 L_w({\bf q}, \omega) &\equiv &|\Psi|^2 \langle e^{i \theta({\bf r}, \tau)} e^{- i\theta({\bf r}', \tau')}\rangle ({\bf q}, \omega)\\ & = & F(q) \Big(\frac{2}{\pi} \ln\frac{\omega_c}{\max(|\omega|,T)} + i \tanh\frac{\omega}{2 T}\Big),~~~ |\omega| \lesssim \omega_c. \label{L}
 \ee
 $|\Psi|^2$ is the amplitude of the order parameter which is considered temperature independent and $\theta({\bf r},\tau)$ is the phase. $F(q)$ is a short-range spatial form factor which includes the amplitude. Such fluctuations are derived only as critical fluctuations at the boundary of the superconducting to ``normal'' states. The temporal correlation length $\xi_{\tau}$ is given by Eq.~(\ref{eq:temp_xi}). The conductivity of the quasi-ordered phase is infinity in the pure limit and has finite superfluid stiffness. But  distinct from superconductivity, both properties change to that of a metal for infinitesimal disorder.

 The theory in the clean limit already gives the crossover temperature where $\xi_\tau^{-1}(r) =T_{\times}$ as a function of $r$ which hugs the  $T=0$ axis exponentially. The fluctuations for $T \gg T_{\times}$ have the form that gives the properties of the Bose metal, as shown below.  However, this crossover temperature becomes large compared to the temperature of measurements at $r$ small enough, so that this is not adequate to understand the wide region in $r$ and temperature of the Bose metal phase.

 \section{Temporal RG with quenched disorder}

\subsection{Quenched disorder distribution}
The disorder is static and labels spatial regions with different local values of $r$, i.e. the local distance from the boundary between the QO and the superconducting phase O in the pure limit.  It is convenient to express the disorder $r$ in terms of the local crossover rates defined by 
\begin{equation}
 \Gamma(r)\equiv\xi_\tau^{-1}(r)
 =\omega_c\exp\!\left(-\frac{b}{\sqrt r}\right).
 \label{eq:local_crossover}
\end{equation}
The
 average over disorder is calculated by determining the 
probability distribution of the crossover rates.  

 If $P(\Gamma)$ is the spatial distribution
of local crossover scales, then the logarithmic shell
$\omega_\ell e^{-d\ell/2}<\Gamma<\omega_\ell e^{d\ell/2}$ has a density of states,
\be
 d N_\ell
 =\int^{\omega_\ell e^{d\ell/2}}_{\omega_\ell e^{-d\ell/2}}~d\Gamma~P(\Gamma)
 \equiv Q_\ell~d\ell+O(d\ell^3),\qquad
 Q_\ell\equiv\omega_\ell P(\omega_\ell).
 \label{eq:Q_definition}
\ee
The procedure to determine the appropriate probability distribution is described now. 
We will consider two forms of disorder, a random Gaussian disorder and glassy disorder.

\subsubsection{Gaussian random disorder}
Suppose the disorder is given by the distribution of  local value $r$ of the Gaussian random form with width $\Delta_r$.
\begin{equation}
\label{rchi}
P(r, \Delta_r)=\frac{1}{\sqrt{2\pi}\Delta_r}
\exp\!\left[-\frac{r^2}{2\Delta_r^2}\right].
\end{equation}
$\Delta_r$ is its Gaussian width. (If $r$ is replaced by $(r-\bar{r})$, where $\bar{r}$ is  the mean distance from the superconducting boundary and then taking a distribution of $\bar{r}$ as well, no essential difference in the results occurs.)
 In the ensuing change of variables we only use the $r>0$ portion of the Gaussian; a Gaussian including  $r<0$ would not be mapped by $\Gamma(r)$.
 
Using Eqs.~(\ref{eq:Q_definition}), (\ref{eq:local_crossover}) and
(\ref{rchi}), the distribution of the local crossover frequencies is
\be
\label{Pxi}
P(\Gamma) &=& \frac{2b^2}{\Gamma[\ln(\omega_c/\Gamma)]^3}
P\!\left(\frac{b^2}{[\ln(\omega_c/\Gamma)]^2},\Delta_r\right).
\ee
This is equivalent to
\be 
\label{Qell}
Q_\ell=2b^2\ell^{-3} P(b^2/\ell^2,\Delta_r).
\ee 
\subsubsection{Glassy disorder}
We consider such a disorder because experiments in the Bose metal and insulator \cite{KKS} have shown characteristic glassy behavior of remanence and hysteresis \cite{MasonKapitulnik2001,Ovadyahu2017}.
It also leads to analytical calculations of the RG equations in the problem. In the glassy case the local crossover scales are distributed uniformly per logarithmic interval, up to a high-frequency cutoff:
\be
 \label{glassy}
 P(\Gamma)=Q_0/\Gamma,
 \ee
 where $Q_0$ is a constant up to near the cut-off.  We need not worry about a normalization $[\ln(\Gamma_{\max}/\Gamma_{\min})]^{-1}$, because no physical result depends on it.  This is familiar from the theory of distribution of two level systems in 
 glasses and spin-glasses \cite{AHV}, where in effect similar distributions enter.

\subsection{AL conductivity diagram, impurity ladder, and transport relaxation}

\label{subsec:al-transport-ladder}

\begin{figure}[!hbtp]
\begin{center}
\includegraphics[width=0.8\textwidth]{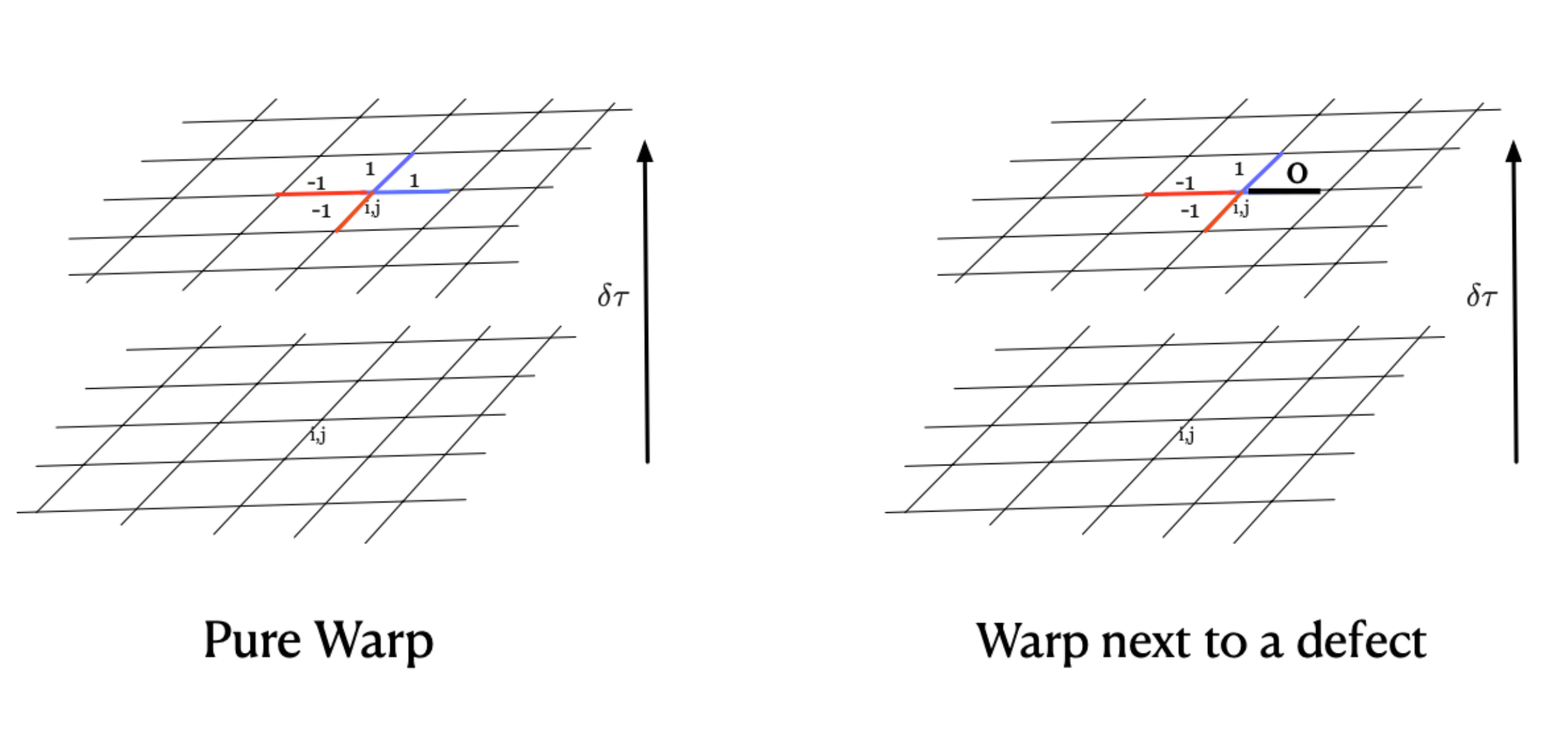}
\end{center}
\caption{A sketch is shown for a warp excitation on the left in the pure limit. A warp/anti-warp changes the phase at a spatial point by $\pm 2\pi$ in the minimum time step. It thereby creates divergence of current $\nabla \cdot j$ between that point and its neighbors which add up to 0. These are denoted by $\pm 1$ along the x and y axes. At the right, the same fluctuation is shown where the point  has a defective neighbor which does not permit a current. The net divergence then is non-zero. The situation returns to that before this event with the arrival of an anti-warp/warp at the same spatial point. All conductivity processes as in the AL diagram we calculate for the conductivity always integrate over  warp-anti-warp pairs, so that conservation law $\nabla \cdot j =0$ integrated over time is obeyed. But such  fluctuations are dissipative.}
\label{fig:warps}
\end{figure}

Disorder acts in two distinct ways: Random Josephson bonds or charging energies or any other kind of impurities which lead to local normal state resistance variations, which  shift the local distance $r$ from the warp-binding boundary, leading to the crossover-scale distribution $P(\Gamma)$ of Sec.~III A. They also allow a locally generated warp of charge $s=\pm1$ to change the electrical current, giving an elastic current-relaxation kernel. Figure~\ref{fig:warps} illustrates and explains this effect. 

For clarity in notation in the ensuing, we reserve $\Gamma$ for a local crossover frequency, $\Gamma_J$ for a transport-relaxation rate, $W_\ell$ for the warp-event rate, and $\mathcal W$ for the impurity transition kernel.

\begin{figure}[!hbtp]
 \begin{center}
 \includegraphics[width= 0.8\columnwidth]{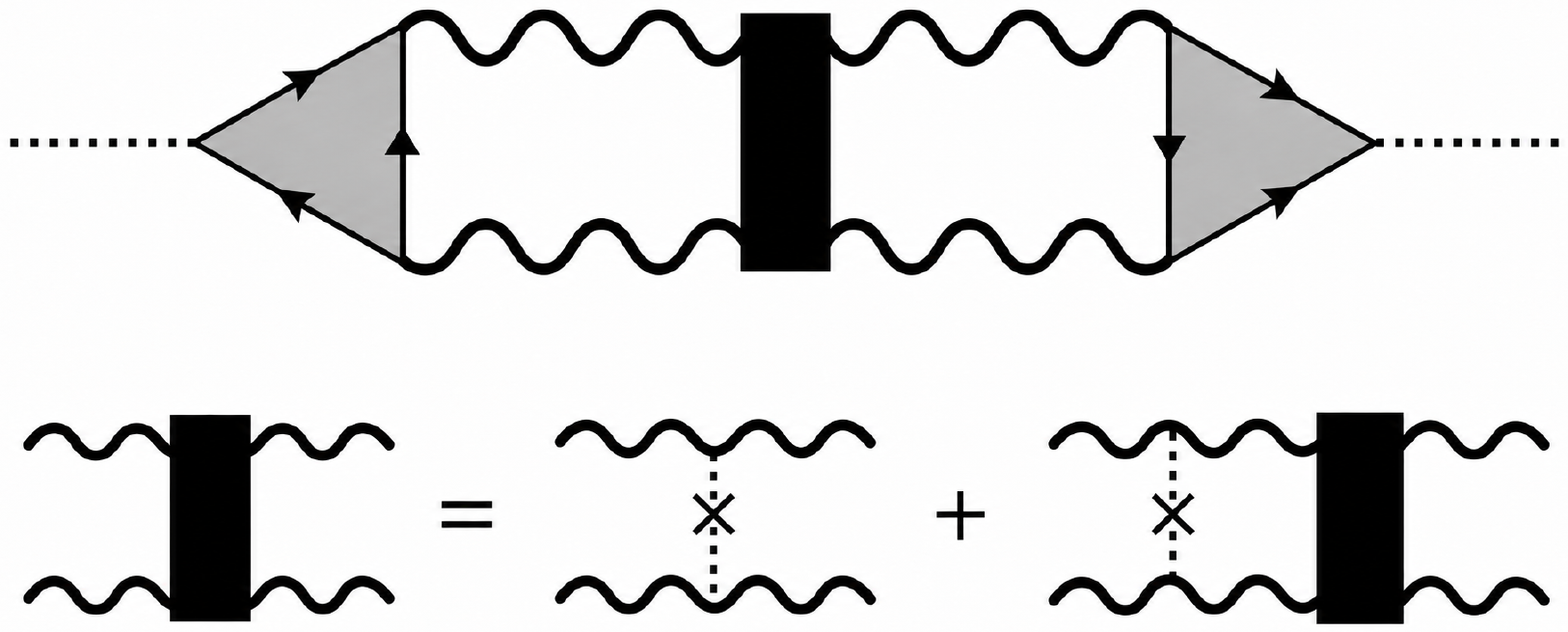} 
 \end{center}
\caption{The Aslamazov-Larkin diagram for transport properties. The wavy lines are the pair propagators with fluctuations of Eq. (\ref{L}) and include self-energy due to quenched disorder.  The dark block shows the ladder of impurity scattering, shown in detail in the sketch at the bottom. The shaded triangles represent the vertex coupling to the fluctuations and include effects of disorder.}
 \label{Fig:AL}
\end{figure}

The conductivity may be calculated from the Aslamazov-Larkin (AL) diagram \cite{AslamazovLarkin1968,LarkinVarlamovBook} shown in Fig. (\ref{Fig:AL}). With no low energy Fermion fluctuations, the Maki-Thompson diagram is irrelevant. 
The AL current--current diagram Fig.~(\ref{Fig:AL}) contains two fluctuating-pair propagators,
triangular current vertices, and the elastic-disorder ladder connecting
them. The vertex with disorder for various different experiments is calculated in Appendix 1.
 
For a local crossover-rate sector $\Gamma$, let
$a=(s,\mathbf q,\nu_n)$, $s=\pm1$, and let $|j_x\rangle$ be the
pair-current vertex, including both warp charges. With the product of pair propagators 
$\mathcal P_\Gamma \equiv L_\Gamma(\mathbf q,i\nu_n)
L_\Gamma(\mathbf q,i\nu_n+i\Omega_m)$, the irreducible elastic impurity kernel
$\mathcal W_\Gamma$ dresses the vertex according to
\begin{equation}
 |\Lambda_x\rangle=|j_x\rangle+
 \mathcal W_\Gamma\mathcal P_\Gamma|\Lambda_x\rangle,
 \qquad
 \Pi^{\rm AL}_{xx,\Gamma}(i\Omega_m)=
 \langle j_x|\mathcal P_\Gamma
 (1-\mathcal W_\Gamma\mathcal P_\Gamma)^{-1}|j_x\rangle.
 \label{eq:AL_ladder_equation}
\end{equation}
$\Pi^{\rm AL}$ is the current-current correlation for the AL diagram.

Eq. (\ref{eq:AL_ladder_equation}) gives the geometric ladder sum of the lower part of Fig.~(\ref{Fig:AL}).
The scattering-out part of the same impurity kernel enters the propagator self-energy; the scattering-in part enters the vertex ladder. For elastic scattering the Bose occupation products cancel between the in and out terms of the collision operator.  We define
\begin{equation}
\gamma_{\mathrm{out}}=\sum_b\mathcal W_{ab},\qquad
\gamma_{\mathrm{in}}=\sum_b\mathcal W_{ab}
\frac{\mathbf j_a\cdot\mathbf j_b}{|\mathbf j_a|^2},\qquad
p_1=\frac{\gamma_{\mathrm{in}}}{\gamma_{\mathrm{out}}},
\label{eq:in_out_new}
\end{equation}
\begin{equation}
\Gamma_{J}=\gamma_{\mathrm{out}}-\gamma_{\mathrm{in}}
=\gamma_{\mathrm{out}}(1-p_1),\qquad
\gamma\equiv (1-p_1).
\label{eq:Gamma}
\end{equation}

Temporal warp--antiwarp statistics calculated in Appendix 3, gives the density of warp event-rate $W_\ell=c_w~\omega_\ell ~y_w^2(\ell)$ per unit logarithmic shell. We choose the convention $c_w=1$ here, while retaining it explicitly in Appendix 3. The single-mode transport approximation identifies $\gamma_{\mathrm{out},\ell}\simeq W_\ell$; hence
\begin{equation}
W_\ell=\omega_\ell y_w^2(\ell),\qquad
\Gamma_{J,\ell}=\gamma W_\ell.
\label{eq:warp_current_rates}
\end{equation}

In the independent Gaussian-bond spatial disorder approximation,
\begin{equation}
J_{ij}=J_0+\delta J_b,\quad
\overline{\delta J_b}=0,\quad
\overline{\delta J_b\delta J_{b'}}=\Delta_J^2\delta_{bb'},
\label{eq:random_bonds_new}
\end{equation}
the dimensionless local current kick may be represented by
$\vartheta=s[\delta J(\mathbf R-\hat x)-\delta J(\mathbf R)]/J_0$.
Writing $\operatorname{Var}(\vartheta)=2g_\rho^2$, with $g_\rho^2=b_w^2\Delta_J^2/J_0^2$ absorbing geometrical factors, its Gaussian characteristic function gives
\begin{equation}
p_m=\overline{e^{im\vartheta}}=e^{-m^2g_\rho^2},\qquad
\gamma=1-p_1=1-e^{-g_\rho^2}.
\label{eq:gaussian_harmonic_new}
\end{equation}
Note that in Eq. (\ref{eq:gaussian_harmonic_new}), the variation in the magnitude of disorder at a given spatial point at any specific  $r$, defined above, is being considered. The distribution of $r$ itself has been defined by the distribution of the crossover rate $P(\Gamma)$.

The retarded, statically subtracted response gives the conductivity at the $\ell$-th shell,
\begin{equation}
 \delta\sigma_{xx,\ell}^R(\Omega)=
 \frac{\delta\Pi_{xx,\ell}^R(\Omega)
       -\delta\Pi_{xx,\ell}^R(0)}{-i\Omega},\qquad
 \delta\Pi^{\rm AL}_{xx,\ell}=
 Q_\ell \Pi^{\rm AL}_{xx,\Gamma=\omega_\ell}d\ell.
 \label{eq:AL_ladder_shell}
\end{equation}

\subsubsection{Conductivity in a shell}
Within the single-current-mode approximation the warp-current response has the event-rate scale $W_\ell$ and the relaxation scale $\Gamma_{J,\ell}=\gamma W_\ell$, so that the conductivity in the shell $\ell-d\ell/2$ to $\ell + d\ell/2$ is
\be
R_Q\sigma^R_\ell(\Omega)=\Phi\Big(\frac{\Omega}{\Gamma_{J,\ell}}\Big).
\ee
$\Phi$ is a scaling function specified below.
 Its current spectral weight
is
\be
\int_0^\infty d\Omega\,\mathrm{Re}\,\sigma^R_\ell(\Omega)
=\frac{\pi CW_\ell}{2R_Q}, 
\ee
where $C$ collects current-vertex and spectral-normalization factors. The proportionality of the warp-sector optical weight to $W_\ell$ is a  single-relaxation-pole approximation,
consistent with this optical weight and Eq.~\eqref{eq:warp_current_rates},
\begin{equation}
 R_Q\sigma^R_\ell(\Omega)
 =\frac{C W_\ell}{\Gamma_{J,\ell} -i\Omega}.
 \label{eq:one_sector_sigma}
\end{equation}

Eq. (\ref{eq:AL_ladder_shell}) is the source contribution to the beta function for $\alpha(\ell)$,
\be
 d\alpha  &\equiv & R_Q\,\mathrm{Re}\,\delta\sigma^R_{xx,\ell}(\omega_\ell)
  = \frac{A_{\ell}}{\gamma} F(u)\,d\ell, \\
 F(u) &\equiv & \frac{u^2}{1+u^2},
 \label{eq:alpha_shell_increment}
\ee
where we have introduced 
\be
u \equiv \gamma y_w^2,~~~~A_{\ell} \equiv C Q_{\ell}.
\ee
In RG, we obtain as usual due to dipole screening a contribution proportional to $y_w^2 \delta \ell$. The resulting closed reduced RG equations are
\begin{equation}
 \begin{aligned}
 \frac{d\alpha}{d\ell}
 &=-2\alpha y_w^2+
 \frac{A_\ell}{\gamma}\,
 \frac{u^2}{1+u^2},\\[3pt]
 \frac{dy_w}{d\ell}&=(1-\alpha)y_w,\qquad
 Q_\ell=\omega_\ell P(\omega_\ell).
 \end{aligned}
 \label{eq:final_coupled_rg}
\end{equation}
The term $1$ in the beta function for $y_w$ is due to rescaling to the ultraviolet which leaves the dimensionless $\alpha$ unaffected. 
 The competition between the two terms in the beta function for $\alpha$
is the important new feature which leads to a constant $y^*_w$ for glassy disorder in $\Gamma$ and a long region
of $\ell$ in which it is nearly a constant for Gaussian disorder in $\Gamma$. In the former case, the fixed point  $\alpha^*=1$ is automatic as may be seen
from the beta function for $y_w$.

\subsubsection{Solution for the glassy disorder}

\begin{figure}[!htbp]
\begin{center}
\includegraphics[width=1.2\textwidth]{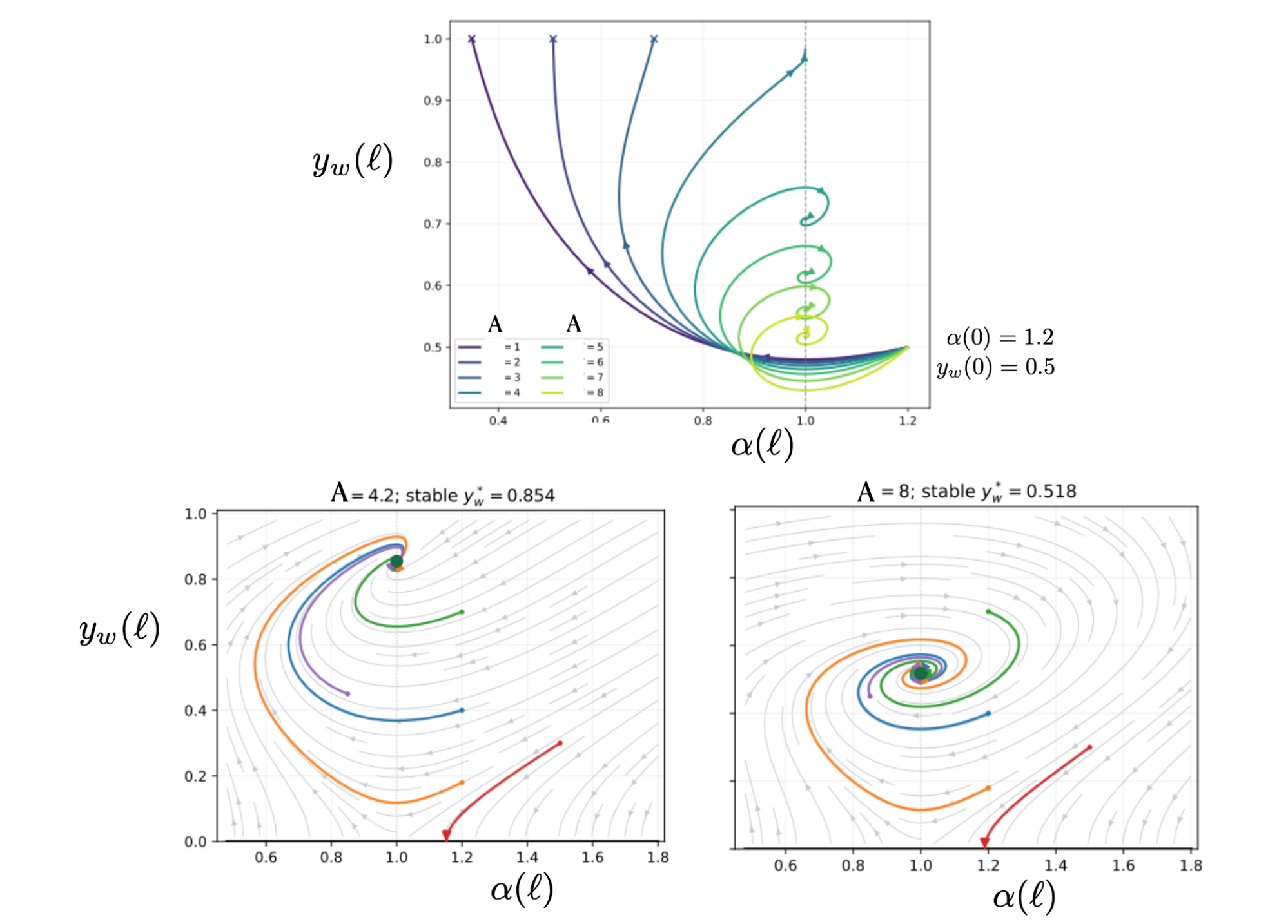}
\end{center}
\caption{RG trajectories for $y_w$ and $\alpha$, controlled by the disorder source $A=CQ_0$ and current-relaxation fraction $\gamma$. Finite-$y_w$ glassy fixed points exist for $A>4$; the selected basin also depends on $\gamma$ and on the ultraviolet initial values. Trajectories outside that basin approach the $y_w=0$ superconducting fixed line or run beyond the dilute-warp regime. In all three panels $\gamma =1$. For $A < 4$, the flow runs to $y_w >1$.}
\label{fig:Flow}
\end{figure}

For  glassy disorder, $Q_\ell=Q_0$. The nonzero fixed-point
conditions then read $\alpha^*=1$ and
$2(1+u_*^2)=A u_*$, with $u_*=\gamma (y^*_{w})^2$
and $A=CQ_0$. The fixed-point solution and separatrices are derived in Appendix 2 on glassy RG flows. Here we present the representative flows in Fig. (\ref{fig:Flow}) and the conclusions of the analysis.

Three qualitatively different trajectories appear in the reduced flow observed in the numerical results in Fig. (\ref{fig:Flow}), which are already evident in an examination of Eqs. (\ref{eq:final_coupled_rg}): \\
(i) Running toward $y_w\to0$ with $\alpha \approx 1$, i.e. the superconducting fixed line. Note that the exponent at the superconducting boundary differs from $1$ and depends on the disorder parameter.\\
(ii) Running towards $y_w > 1$ where the perturbative RG fails, but which may be recognized as flow towards strong proliferation of warps, characteristic of the
completely disordered phase as in the Insulator.\\
(iii) Approaching the attractive finite-fugacity fixed point $0<y_w^*<1$, $\alpha^*=1$, which supports the ideal glassy Bose-metal regime, as calculations below will show.

The basins depend on both initial conditions $\alpha(0)$ and $y_w(0)$, as well as $A$ and $\gamma$; $\alpha(0)$ is tied to the normal-state conductance. The initial fugacities are kept low in all the flows consistent with the dilute warp approximation, (fugacity in the RG equations only to $O(y_w^2)$) on which the theory is based, just as is  the KT theory for vortices.

\begin{figure}[!hbtp]
\begin{center}
\includegraphics[width=1.0\textwidth]{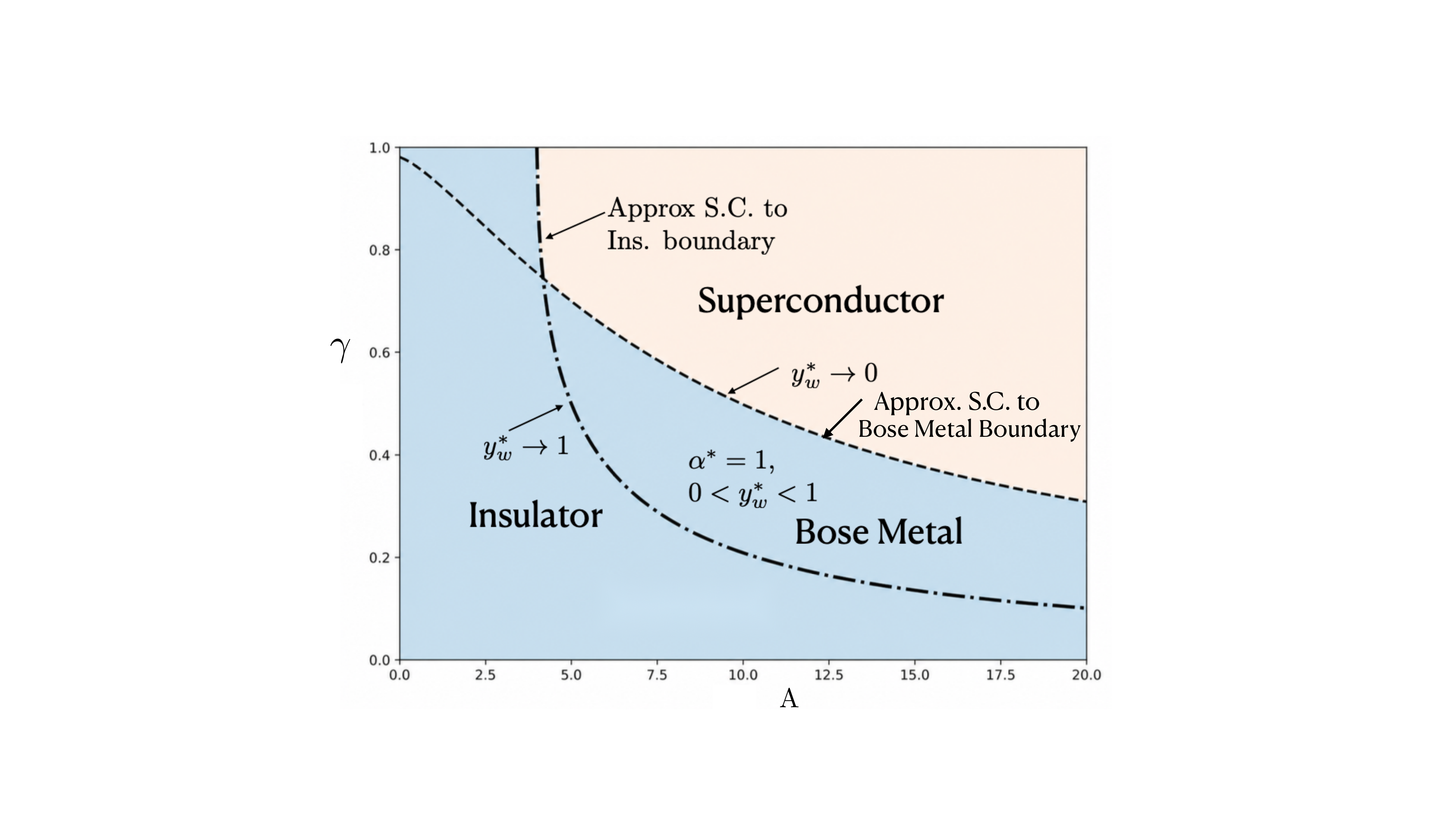}
\end{center}
\caption{Schematic phase boundaries of the reduced glassy RG in the $\gamma$--$A=CQ_0$ plane for the initial conditions used in the calculations. The dashed boundary separates trajectories attracted to the superconducting fixed line from the finite-fugacity Bose-metal basin; the dot-dashed boundary indicates the onset of strong warp proliferation, beyond the dilute-warp approximation. The boundaries are not universal without specifying the ultraviolet fugacity and conductance. For a starting point on the bound side of the separatrix the whole plane is superconducting, and far on the free side no superconductivity appears in the range shown.  At a fixed starting point, larger $A$ or larger $\gamma$ leads from strong warp proliferation to the Bose metal and on to the superconductor.}
\label{fig:PhDia_glassy}
\end{figure}

The resulting phase-boundary diagram from the numerics is shown in Fig.~\ref{fig:PhDia_glassy}.

\subsection{Gaussian random disorder}
For the Gaussian distribution, $Q_\ell$ is given by Eq.~\eqref{Qell}. For a distribution smooth at $r=0$, $Q_\ell\sim 2b^2 P(0,\Delta_r)/\ell^3$ at large $\ell$, so the conductivity source weakens. Thus the ideal glassy fixed point is generally replaced by an extended finite-scale crossover rather than a true scale-invariant phase. The flow can ultimately approach the $y_w=0$ superconducting regime or leave the dilute-warp domain at strong coupling, depending on initial conditions.

\begin{figure}[!hbtp]
\begin{center}
\includegraphics[width=0.8\textwidth]{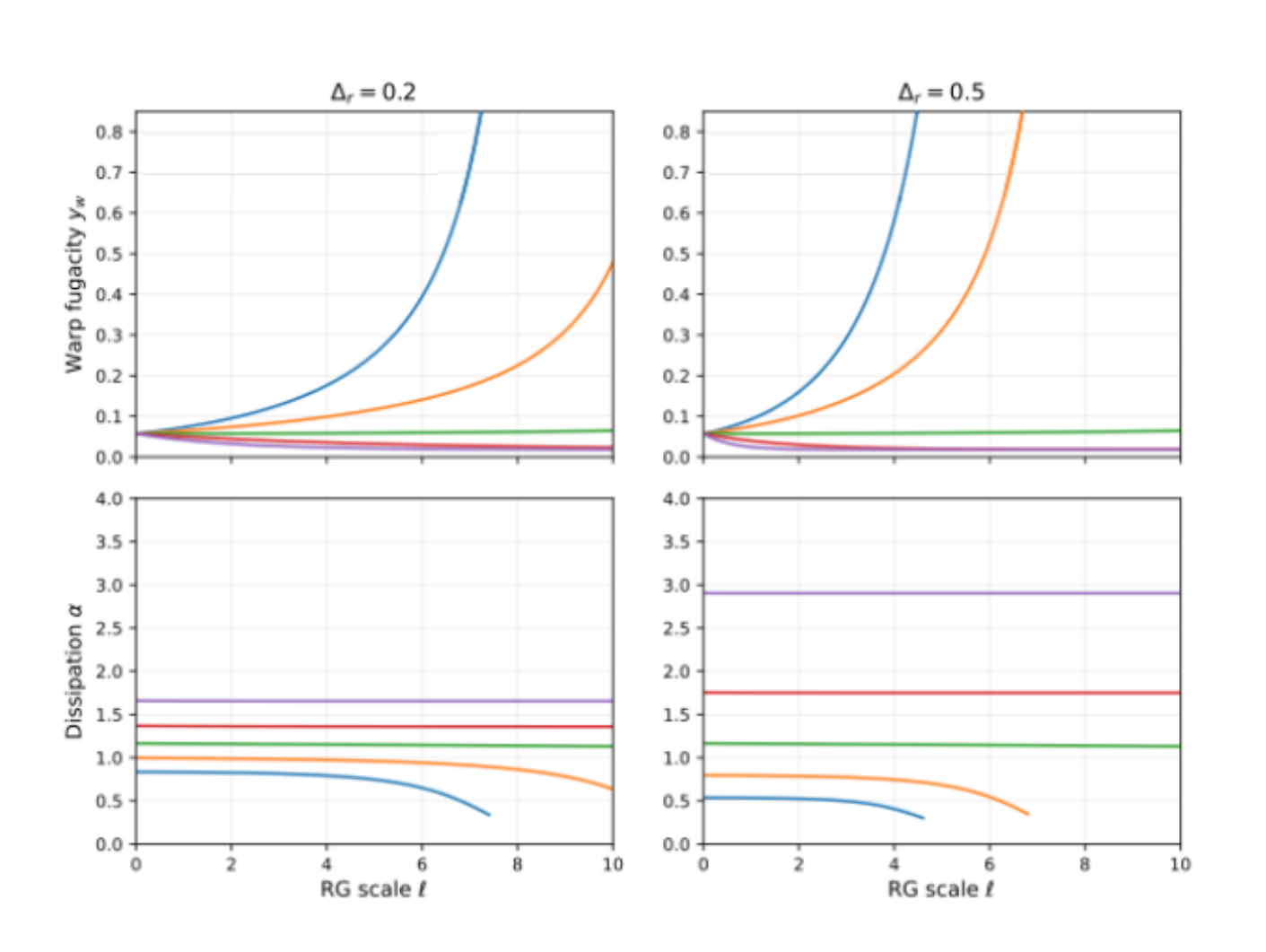}
\end{center}
\caption{The RG flows for $y_w$ and $\alpha$ for the Gaussian distribution of the local crossover frequencies. The widths of the Gaussian are $0.2$ and $0.5$ in the left and right figure respectively. The ultraviolet $\ell =0$ value $y_w(0)$ for all shown curves is $0.04$, the values $\alpha(0)$ are as shown and represented in the same colors in the top curves. When the values of $\alpha(\ell)$ are close to $1$, the correlation functions are close to $1/|\tau|$ form. }
\label{fig:GaussFlow}
\end{figure}

We may then ask the experimentally meaningful question  whether $T_{\times}$, the crossover above which such a property is maintained is well below the experimental window.
This situation cannot be easily analyzed analytically. We give the RG flows illustrating the behavior in Fig. (\ref{fig:GaussFlow}), where the flows as a function of $\ell$  of $y_w$ are plotted in the top part and that of $\alpha$ in the bottom part, for different initial conditions on them for two different values of the disorder parameter. The colors denote in the top the same starting values $\alpha$ as at the bottom.
It is evident that at small $\Delta_r$, the flow of $y_w$ depends sensitively on $\alpha(0)$. Only for $\alpha(0)$ very close to $1$ does the fugacity remain a constant in the range of $\ell$ plotted, and flows either towards $1$ or $0$. For larger $\alpha(0)$, the range of finite $y_w(\ell)$ is extended. As we show below, one has critical behavior giving the observed properties only in the range in which $y_w(\ell)$ is a constant while $\alpha(\ell)$ is close to $1$. Note that $\ell \approx 10$ corresponds to a temperature $T \approx 10^{-4} \omega_c$, where $\omega_c$ is the temperature at which one begins to see resistivity departing either towards superconducting or insulating behavior. Thus in the range of experiments, it is adequate to have Gaussian disorder if the parameters are as discussed. But the Bose metal properties are not possible for this form of disorder at $T \to 0$.

\section{Phase correlations in the Bose Metal Phase}

We now give results for  the correlation function 
\begin{equation}
L({\bf{r}}, \tau; {\bf r}', \tau') = |\Psi|^2\,\big\langle e^{i \theta({\bf r}, \tau)}\,e^{-i \theta({\bf r'}, \tau')}\big\rangle,
\label{eq:L_def}
\end{equation}
which is essential to derive the properties in the Bose metal phase. The calculations follow the generalization to quantum fluctuations of the procedure used by Jos\'e et al. \cite{Jose1977} for the classical xy model, and has already been given in detail in the supplementary section of Ref.~\cite{HouVarma2016}.

We examine the long-time pair correlator in the reduced disordered quantum-XY warp RG with a finite, attractive fugacity fixed point. We consider only the glassy case; the results for Gaussian disorder are almost the same in the range specified.  Keeping the screening of the logarithmic warp interaction already incorporated in the beta functions, we derive the stability exponents and the allowed long-time corrections to a putative $1/|\tau|$ pair correlator.  

We use $u=\gamma y_w^2$ and $A=CQ_0$, consistent with Eq.~\eqref{eq:final_coupled_rg} and the glassy fixed-point analysis in Appendix 2. The nonzero fixed points satisfy $\alpha_*=1$ and
\begin{equation}
2(1+u_*^2)=A u_*,\qquad
u_\pm=\frac{A\pm\sqrt{A^2-16}}{4},\qquad A>4.
\label{eq:roots}
\end{equation}
The lower branch $0<u_-<1$ is attractive within the two-coupling flow, while the upper branch is a saddle. Linearizing with $\alpha=1+\delta\alpha$ and $u=u_*+\delta u$ gives
\begin{equation}
\frac{d}{d\ell}\begin{pmatrix}\delta\alpha\\\delta u\end{pmatrix}
=M_*\begin{pmatrix}\delta\alpha\\\delta u\end{pmatrix},\qquad
M_*=\begin{pmatrix}
-2u_*/\gamma & \dfrac{2(1-u_*^2)}{\gamma(1+u_*^2)}\\[4pt]
-2u_* & 0
\end{pmatrix}.
\label{eq:M}
\end{equation}
\begin{equation}
\lambda_\pm=-\frac{u_*}{\gamma}
\pm\sqrt{\frac{u_*^2}{\gamma^2}
-\frac{4u_*(1-u_*^2)}{\gamma(1+u_*^2)}}.
\label{eq:eig}
\end{equation}
When the discriminant is negative, write $\lambda_\pm=-p\pm iq$ with
\begin{equation}
p=\frac{u_*}{\gamma}=y_{w*}^2,\qquad
q=\sqrt{\frac{4u_*(1-u_*^2)}{\gamma(1+u_*^2)}-
\frac{u_*^2}{\gamma^2}}.
\label{eq:pq}
\end{equation}
The inequality $q^2>0$ determines whether the approach is oscillatory; it therefore depends explicitly on $\gamma$. If the pair operator overlaps with these irrelevant eigenoperators, its asymptotic long-time correlator has the form
\begin{equation}
L(\tau,0)=\frac{\mathcal A_*}{|\tau|}
\left[1+B\left(\frac{\tau_c}{|\tau|}\right)^p
\cos\left(q\ln\frac{|\tau|}{\tau_c}+\phi\right)+\cdots\right].
\label{eq:correction}
\end{equation}
If the eigenvalues are real and negative, the correction is instead a sum of the powers $(\tau_c/|\tau|)^{-\lambda_+}$ and $(\tau_c/|\tau|)^{-\lambda_-}$. At $A=4$ the fixed points merge at $u_*=1$, where the eigenvalues are $0$ and $-2/\gamma$; nonlinear terms control the marginal direction. The leading $1/|\tau|$ form remains the prediction giving the imaginary part of the fluctuations to be of the Planckian form of Eq. (\ref{L}), and the Bose metal properties calculated below. This also holds for the Gaussian flow in the range already discussed.

\subsubsection{Consequences for physical response}
The preceding RG establishes an attractive finite-fugacity fixed point for the ideal glassy distribution and an extended nearly critical crossover for smooth Gaussian disorder. We now use the same warp correlations and the AL current vertex to calculate observable properties. In contrast to Sec.~III, which evaluates the conductivity at the running matching frequency $\omega_\ell$ to obtain the dissipative beta function, the physical response below is evaluated at the measurement frequency $\Omega$, including its dc limit.

 \section{Calculation of Properties with the Planckian correlation function}
 
\subsection{Electrical conductivity}

The AL current-current diagram and its impurity ladder have already been introduced in Sec.~\ref{subsec:al-transport-ladder} and Fig.~\ref{Fig:AL}. The clean-limit warp current is not relaxed by symmetric bonds; the sketch now in Fig.~\ref{fig:warps} illustrates how a defective bond permits current relaxation. The same ladder gives the physical regular conductivity at external frequency $\Omega$, with the renormalized low-energy warp-event rate $W$:
\begin{equation}
R_Q\sigma_{\rm AL}^{R}(\Omega)=\frac{CW}{\Gamma_J-i\Omega},\qquad
\Gamma_J=\gamma W.
\label{eq:conductivity_physical}
\end{equation}
Its dc limit is
\begin{equation}
R_Q\sigma_{\rm dc}=\frac{C}{\gamma}.
\label{eq:dc_transport}
\end{equation}
The normalized spectral weight is $\mathrm{Re}\int_0^\infty d\Omega\,\sigma_{\rm AL}^{R}(\Omega)=\pi CW/(2R_Q)$. The rate $W$ cancels from the dc ratio provided the same scale controls the regular current spectral weight and $\Gamma_J$. In the clean limit $\gamma\to0$ the finite-weight regular peak sharpens into a $\delta(\Omega)$ contribution.

\subsubsection{Finite $q$ and $\omega =0$ conductivity and flux-quantization}
One can calculate the AL diagram for properties at $\omega =0$ as a function of small ${\bf q}$. This gives the pair susceptibility, which in an (isotropic) superconductor is 
\be
K_{sc}({\bf q},0) = \rho_s\Big(\delta_{ij} -\frac{q_iq_j}{q^2}\Big) + \chi_{dia}q^2 + \ldots.
\ee
The first purely transverse term provides the superconducting London stiffness and therefore the Meissner effect as well as the flux-quantization. The second is the diamagnetic susceptibility. In the BM phase $\rho_s$ is $0$, so that there is no Meissner effect. But
\be
K_{BM}(q,0) & \approx & D_{pair} \frac{\xi_J^2 q^2}{1+ \xi_J^2 q^2} \\
\xi_J^2 & \approx & \frac{\ell_w^2}{4} \frac{e^{-g_{\rho}^2}}{1- e^{-g_{\rho}^2}}.
\ee
This provides a large non-universal diamagnetism. But equally interesting, if there is a ring of characteristic size $L \lesssim \xi_J$, the pair phase remains coherent around the loop and the free-energy, diamagnetic susceptibility and resistance are periodic under flux $\phi \to \phi + \phi_0$.

\subsection{Thermopower}
Let us consider the generic case in which in the {\it normal} state there is no particle-hole symmetry. For the quantum problem, we now show that, even with a finite superconducting amplitude $|\Psi|$, particle-hole symmetry cannot be invoked, because virtual processes across the superconducting gap provide the necessary particle-hole asymmetry to get a finite thermopower and its observed interesting temperature dependence.

\subsubsection{Particle-hole asymmetry}
 In the phase-only theory, ``particle'' and ``hole'' refer to adding or removing a Cooper pair relative to the equilibrium pair density.   An instructive microscopic starting point is the rotor Hamiltonian
\begin{equation}
H_R=\frac{U}{2}\sum_i(n_i-n_{g,i})^2
-\sum_{\langle ij\rangle}J_{ij}
\cos(\theta_i-\theta_j).
\label{eq:rotor}
\end{equation}
Here $n_{g,i}$ is an offset charge. Microscopically such a term arises for example from an energy-dependent electronic density of states near the chemical potential $\mu$ in the normal state or a disorder which is not symmetric in charge density. (These would lead to a mean field transition temperature with $dT_c/d\mu \ne 0$). 

Integrating over $n_i$ gives the action,
\begin{equation}
S_\tau=\int\dd\tau\sum_i
\left(
\frac{1}{2U}(\partial_\tau\theta_i)^2
+i n_{g,i}\partial_\tau\theta_i
\right).
\label{eq:phase-time-action}
\end{equation}
The quadratic term is even under pair--hole conjugation.  The second term
is the offset-charge or Berry-phase term.  For a compact phase,
\begin{equation}
\int d\tau\,\partial_\tau\theta_i=2\pi W_i,
\end{equation}
where $W_i$ are integer temporal winding numbers.  Consequently
\begin{equation}
S_B=i 2\pi\sum_i n_{g,i}W_i.
\label{eq:Berry-winding}
\end{equation}
The second term in Eq.~\eqref{eq:phase-time-action}
is a total derivative for smooth configurations and would give zero. But it is nontrivial in the compact topological sectors.  It distinguishes the phases of positive and negative temporal events and hence affects the warp correlator even though the amplitude remains fixed. Such a term is present even with a finite superconducting amplitude. It can be seen to be due to virtual fluctuations across the gap, as Berry phase contributions always are.

At the level of the pair propagator, the leading consequence of the asymmetry is a reactive term, odd in frequency, in the inverse retarded propagator,
\begin{equation}
L_w^{-1}({\bf q},\omega)
=L_{w,0}^{-1}({\bf q},\omega)
+\delta L^{-1}({\bf q},\omega),
\qquad
\delta L^{-1}({\bf q},\omega)
=\eta_{\rm ph}({\bf q})\,\frac{\omega}{E_{\rm ph}},
\label{eq:inverse-asymmetry}
\end{equation}
where $L_{w,0}$ is the particle--hole symmetric propagator of Eq.~(\ref{L}), $E_{\rm ph}$ is the energy scale over which the normal-state density of states varies, and $\eta_{\rm ph}$ is real and proportional to the offset charge $n_g$. This term is the counterpart, for the phase propagator, of the imaginary part of the relaxation coefficient in time-dependent Ginzburg--Landau theory, which is proportional to $\partial T_c/\partial\mu$ \cite{LarkinVarlamovBook}. We normalize $\eta_{\rm ph}$ so that $\eta_{\rm ph}({\bf q})F(q)$ is dimensionless, with $F(q)$ the form factor in Eq.~(\ref{L}).

The same normal-state asymmetry also appears in the fermionic triangles:
\begin{equation}
M^{e}_x({\bf q},\omega)
=M_{0,x}^{e}({\bf q})
\left[
1+\beta_{\rm ph}({\bf q})\,
\frac{\omega}{E_{\rm ph}}+\cdots
\right],
\qquad M_{0,x}^{e}({\bf q})=M_\Delta\, q_x ,
\label{eq:asymmetric-triangle}
\end{equation}
with $M_\Delta$ calculated in Appendix 1 and $\omega$ the mean frequency of the two pair lines attached to the triangle.
Consequently the thermopower receives two contributions: one from the warp propagator through $\eta_{\rm ph}$ and one from the triangular vertices through $\beta_{\rm ph}$.  Both descend from the same normal-state lack of symmetry.  

\subsubsection{General expressions for the pair channel}

The longitudinal transport coefficients of the pair (warp) channel are defined by
\begin{equation}
j_x=\sigma_{xx}^{w}E_x-\alpha_{xx}^{w}\,\partial_xT,\qquad
j^{Q}_x=T\alpha_{xx}^{w}E_x-\tilde\kappa_{xx}^{w}\,\partial_xT ,
\end{equation}
and are given by the Kubo formulas
\begin{equation}
\sigma_{xx}^{w}=\lim_{\Omega\to0}\frac{\mathrm{Im}\,\Pi^{R}_{J_xJ_x}(\Omega)}{\Omega},\qquad
\alpha_{xx}^{w}=\frac{1}{T}\lim_{\Omega\to0}\frac{\mathrm{Im}\,\Pi^{R}_{J_xJ^Q_x}(\Omega)}{\Omega},\qquad
\tilde\kappa_{xx}^{w}=\frac{1}{T}\lim_{\Omega\to0}\frac{\mathrm{Im}\,\Pi^{R}_{J^Q_xJ^Q_x}(\Omega)}{\Omega}.
\label{eq:Kubo}
\end{equation}
The thermopower and the thermal conductivity at zero electric current are
\begin{equation}
S_w=\frac{\alpha_{xx}^{w}}{\sigma_{xx}^{w}},\qquad
\kappa_{xx}^{w}=\tilde\kappa_{xx}^{w}-T\,\frac{(\alpha_{xx}^{w})^2}{\sigma_{xx}^{w}} .
\label{eq:S-kappa-def}
\end{equation}
For the Aslamazov--Larkin diagram the heat-current and electric-current vertices are related by \cite{UssishkinSondhiHuse2002,Ussishkin2003}
\begin{equation}
M_x^{Q}({\bf q};\omega,\Omega)
=-\frac{\omega+\Omega/2}{e^*}\,
M_x^{e}({\bf q};\omega,\Omega),
\qquad e^*=2e,
\label{eq:heat-vertex}
\end{equation}
where $\omega$ and $\omega+\Omega$ are the frequencies of the two pair lines and the sign corresponds to carriers of charge $-e^*$. The frequency is the average of the incoming and outgoing pair frequencies; in the dc limit each heat vertex therefore inserts a factor $-\omega/e^*$.

Each of the three correlators in Eq.~(\ref{eq:Kubo}) is the AL diagram of Fig.~\ref{Fig:AL} with the appropriate vertices. With the spectral representation of the two pair propagators, $L_w''\equiv \mathrm{Im}\, L_w^{R}$, the dc limit of the bubble is
\begin{equation}
\lim_{\Omega\to0}\frac{\mathrm{Im}\,\Pi^{R}_{ab}(\Omega)}{\Omega}
=\frac{1}{\pi}\int\!\frac{d^2q}{(2\pi)^2}\int_{-\infty}^{\infty}\!d\omega
\left(-\frac{\partial n_B}{\partial\omega}\right) m_a m_b\,
\big[M^{e}_x({\bf q},\omega)\big]^2\big[L_w''({\bf q},\omega)\big]^2,
\label{eq:bubble-dc}
\end{equation}
where $a,b\in\{J,J^Q\}$, $m_{J}=1$, $m_{J^Q}=-\omega/e^*$, and $n_B$ is the Bose function. For the Planckian spectrum, $L_w''\propto\tanh(\omega/2T)$, the thermal factors combine according to the identity
\begin{equation}
\left(-\frac{\partial n_B}{\partial\omega}\right)\tanh^2\frac{\omega}{2T}
=\frac{1}{4T}\,\sech^2\frac{\omega}{2T}
=-\frac{\partial f}{\partial\omega},
\label{eq:bose-fermi-identity}
\end{equation}
with $f(\omega)=(e^{\omega/T}+1)^{-1}$ the Fermi function. The transport integrals of marginal pair fluctuations are therefore of the Sommerfeld form familiar from fermions, with the pair charge in place of the electron charge. It is convenient to define the transport function
\begin{equation}
\Xi(\omega)\equiv\frac{1}{\pi}\int\!\frac{d^2q}{(2\pi)^2}\,
\big[M^{e}_x({\bf q},\omega)\big]^2
\left[\frac{L_w''({\bf q},\omega)}{\tanh(\omega/2T)}\right]^2 ,
\label{eq:Xi-def}
\end{equation}
which is a constant, $\Xi_0$, in the particle--hole symmetric case, and the moments
\begin{equation}
I_n\equiv\int_{-\infty}^{\infty}\!d\omega\left(-\frac{\partial f}{\partial\omega}\right)\omega^n\,\Xi(\omega),
\qquad
\langle\omega^n\rangle_{\Xi}\equiv\frac{I_n}{I_0}.
\label{eq:moments}
\end{equation}
The elastic impurity ladder of Sec.~\ref{subsec:al-transport-ladder} conserves the pair frequency $\omega$ and therefore dresses the electric and the heat vertices identically. In the single-mode approximation it multiplies the three correlators by the same factor, so that
\begin{equation}
\sigma_{xx}^{w}=\frac{D_{ee}}{\Gamma_J},
\qquad
\alpha_{xx}^{w}=\frac{D_{eQ}}{T\Gamma_J},
\qquad
\tilde\kappa_{xx}^{w}=\frac{D_{QQ}}{T\Gamma_J}
\label{eq:same-ladder}
\end{equation}
with
\begin{equation}
D_{ee}=\mathcal N I_0,\qquad
D_{eQ}=-\frac{\mathcal N}{e^*}\,I_1,\qquad
D_{QQ}=\frac{\mathcal N}{e^{*2}}\,I_2 ,
\label{eq:Dab}
\end{equation}
where the common normalization $\mathcal N$ is fixed by Eq.~(\ref{eq:conductivity_physical}), $D_{ee}=CW/R_Q$. The current-relaxation rate and the normalization cancel from the ratios, and we obtain
\begin{equation}
S_w=-\frac{1}{e^*T}\,\langle\omega\rangle_{\Xi},
\qquad
L_w\equiv\frac{\kappa_{xx}^{w}}{\sigma_{xx}^{w}T}
=\frac{1}{(e^*T)^2}\Big[\langle\omega^2\rangle_{\Xi}-\langle\omega\rangle_{\Xi}^2\Big].
\label{eq:S-general}
\end{equation}
Equations~(\ref{eq:S-general}) are the generalization to the pair channel of the Mott formula and of the Wiedemann--Franz law. They hold for any elastic current-relaxation mechanism, and also for the bare AL bubble without the ladder, for which the three coefficients are given directly by Eq.~(\ref{eq:bubble-dc}); they require only the Planckian form of $L_w''$ and the vertex relation Eq.~(\ref{eq:heat-vertex}). The thermopower thus measures the first moment of the transport function, i.e.\ its part odd in $\omega$.

\subsubsection{Marginal asymmetry and the $T\ln T$ term}

The real part of the particle--hole symmetric propagator follows from the Kramers--Kronig transform of its Planckian imaginary part, cut off at $|\omega|=\omega_c$,
\begin{equation}
L_{w,0}'({\bf q},\omega)=\frac{2}{\pi}\,F(q)\,\mathcal L(\omega,T),
\qquad
\mathcal L(\omega,T)\equiv\ln\frac{\omega_c}{2\pi T}-\mathrm{Re}\,\psi\!\left(\frac12+\frac{i\omega}{2\pi T}\right),
\label{eq:Lprime_exact}
\end{equation}
where $\psi$ is the digamma function and corrections are of order $\omega^2/\omega_c^2$. The function $\mathcal L$ interpolates between $\ln(\omega_c/|\omega|)$ for $|\omega|\gg T$ and $\ln(2e^{\gamma_E}\omega_c/\pi T)$ for $|\omega|\ll T$, with $\gamma_E$ Euler's constant; it is the precise form of $\ln[\omega_c/\max(|\omega|,T)]$ in Eq.~(\ref{L}).

The logarithmic real part did not enter the electrical conductivity because the dissipative dc response involves only $(L_w'')^2$. It enters the thermopower through the asymmetry, Eq.~(\ref{eq:inverse-asymmetry}). To first order in $\eta_{\rm ph}$,
\begin{equation}
\delta L_w=-L_{w,0}^{2}\,\delta L^{-1},
\qquad
\delta L_w''=-2\,\delta L^{-1}\,L_{w,0}'\,L_{w,0}'' ,
\label{eq:delta-L-imag}
\end{equation}
and hence
\begin{equation}
\big[L_w''\big]^2=\big[L_{w,0}''\big]^2\Big\{1-4\,\delta L^{-1}L_{w,0}'\Big\}
=\big[L_{w,0}''\big]^2
\left\{1-\frac{8}{\pi}\,\eta_{\rm ph}({\bf q})F(q)\,\frac{\omega}{E_{\rm ph}}\,\mathcal L(\omega,T)\right\}.
\label{eq:odd-log-weight}
\end{equation}
Including the vertex asymmetry, Eq.~(\ref{eq:asymmetric-triangle}), which contributes a factor $1+2\beta_{\rm ph}\omega/E_{\rm ph}$ from the two triangles, the transport function Eq.~(\ref{eq:Xi-def}) becomes
\begin{equation}
\Xi(\omega)=\Xi_0\left\{1+\frac{\omega}{E_{\rm ph}}
\left[2\bar\beta_{\rm ph}-\frac{8}{\pi}\,\bar\lambda_{\log}\,\mathcal L(\omega,T)\right]
+O\!\left(\frac{\omega^2}{E_{\rm ph}^2}\right)\right\},
\label{eq:Xi-expanded}
\end{equation}
with the momentum averages
\begin{equation}
\bar\lambda_{\log}\equiv\big\langle\eta_{\rm ph}({\bf q})F(q)\big\rangle_{{\bf q}},\qquad
\bar\beta_{\rm ph}\equiv\big\langle\beta_{\rm ph}({\bf q})\big\rangle_{{\bf q}},\qquad
\langle g\rangle_{{\bf q}}\equiv
\frac{\int d^2q\;q_x^2F^2(q)\,g({\bf q})}{\int d^2q\;q_x^2F^2(q)} .
\label{eq:q-averages}
\end{equation}
Thus the particle--hole asymmetry produced by the Berry term, when combined with the marginal real part of the warp propagator, generates a non-analytic odd term $\propto\omega\ln|\omega|$ in the transport function, which is precisely what is required for a $T\ln T$ thermopower. The asymmetry of the triangles gives an analytic odd term and hence a contribution linear in $T$.

The required integrals are
\begin{equation}
\int_{-\infty}^{\infty}\!d\omega\left(-\frac{\partial f}{\partial\omega}\right)\omega^2=\frac{\pi^2T^2}{3},
\qquad
\int_{-\infty}^{\infty}\!d\omega\left(-\frac{\partial f}{\partial\omega}\right)\omega^2\,\mathcal L(\omega,T)
=\frac{\pi^2T^2}{3}\left[\ln\frac{\omega_c}{T}+c_0\right],
\label{eq:thermo-integrals}
\end{equation}
with
\begin{equation}
c_0=\gamma_E+\frac13-\ln 2\pi\simeq-0.927 .
\label{eq:c0}
\end{equation}
Inserting Eqs.~(\ref{eq:Xi-expanded}) and (\ref{eq:thermo-integrals}) in Eq.~(\ref{eq:S-general}) and restoring $\hbar$ and $k_B$, we obtain
\begin{equation}
S_w
=\frac{k_B}{e^*}\,
\frac{k_BT}{E_{\rm ph}}
\left\{\frac{8\pi}{3}\,\bar\lambda_{\log}
\left[
\ln\frac{\hbar\omega_c}{k_BT}+c_0
\right]
-\frac{2\pi^2}{3}\,\bar\beta_{\rm ph}\right\}.
\label{eq:S-TlogT}
\end{equation}
Several remarks are in order:

(i) The leading low-temperature behavior is $S_w/T\propto\ln(0.40\,\hbar\omega_c/k_BT)$, since $e^{c_0}\simeq0.40$. The constant $c_0$ in Eq.~(\ref{eq:c0}) refers to a sharp cutoff of the Planckian spectrum at $\omega_c$; a smooth cutoff changes it by a number of order unity, which amounts to a redefinition of $\omega_c$. The coefficient of the logarithm does not depend on the cutoff.

(ii) The sign of $S_w$ at low temperature is that of $\bar\lambda_{\log}$, i.e.\ it is determined by the sign of the normal-state particle--hole asymmetry. Its scale is set by $k_B/e^*\simeq43~\mu$V/K times the small ratio $k_BT/E_{\rm ph}$, enhanced by the logarithm.

(iii) $S_w$ does not contain $\Gamma_J$, $W$ or $C$. In contrast to the conductivity, Eq.~(\ref{eq:dc_transport}), the thermopower is therefore independent of the strength of the disorder which relaxes the current, and it is the same function of temperature in samples with different plateau resistances, provided the particle--hole asymmetry is the same.

(iv) Equation~(\ref{eq:S-TlogT}) holds in the range $\xi_\tau^{-1}\ll k_BT/\hbar\ll\omega_c$ in which the propagator has the Planckian form. For a region with a local crossover rate $\Gamma>k_BT/\hbar$ the logarithm is cut off at $\ln(\omega_c/\Gamma)$ and the thermopower of that region is linear in $T$.

(v) The corrections to Eq.~(\ref{eq:S-TlogT}) are of relative order $(k_BT/E_{\rm ph})^2$.

\subsection{Thermal conductivity and the Lorenz ratio}

The second of Eqs.~(\ref{eq:S-general}) gives the thermal conductivity of the pair channel with no further calculation. From Eqs.~(\ref{eq:Xi-expanded}) and (\ref{eq:thermo-integrals}), $\langle\omega^2\rangle_{\Xi}=\pi^2T^2/3$ up to corrections of relative order $(k_BT/E_{\rm ph})^2$, while $\langle\omega\rangle_{\Xi}^2$ is smaller than $\langle\omega^2\rangle_{\Xi}$ by a factor of order $(k_BT/E_{\rm ph})^2\ln^2(\hbar\omega_c/k_BT)$. Therefore
\begin{equation}
\kappa_{xx}^{w}=\frac{\pi^2}{3}\left(\frac{k_B}{e^*}\right)^2T\,\sigma_{xx}^{w},
\qquad
L_w=\frac{\pi^2}{3}\left(\frac{k_B}{e^*}\right)^2=\frac{L_0}{4},
\qquad
L_0\equiv\frac{\pi^2}{3}\left(\frac{k_B}{e}\right)^2 .
\label{eq:Lorenz-pair}
\end{equation}
The pair channel obeys the Wiedemann--Franz law with the Lorenz number of carriers of charge $2e$, one quarter of the Sommerfeld value $L_0$. The origin of this result is the identity Eq.~(\ref{eq:bose-fermi-identity}): for the Planckian spectrum the bosonic thermal factors reduce to the derivative of the Fermi function, so that the heat and the charge carried by the pair fluctuations are weighted exactly as for fermions with an energy-independent transport function. The result is independent of $\Gamma_J$, of $C$, of the form factor $F(q)$ and of the distribution of disorder; it relies only on the Planckian form of the spectrum, on the elastic character of the current relaxation, and on the charge of the carriers. Since the thermal conductivity is finite and proportional to $T\sigma^w_{xx}$, the Bose metal is also distinguished from a superconductor, in which the condensate carries charge but no entropy.

A measurement of the Lorenz ratio is thus a direct test of the theory. The measured quantity includes the channels in parallel with the pairs. If fermionic excitations contribute a parallel conductance $\sigma_N$ which obeys the Wiedemann--Franz law with $L_0$, as is the case for elastic impurity scattering, the total electronic Lorenz ratio is
\begin{equation}
\frac{L}{L_0}=\frac{\sigma_N+\sigma_{xx}^{w}/4}{\sigma_N+\sigma_{xx}^{w}}
=1-\frac34\left(1-\frac{R_{\rm sat}}{R_N}\right),
\label{eq:Lorenz-total}
\end{equation}
where $R_{\rm sat}=1/(\sigma_N+\sigma^{w}_{xx})$ is the measured plateau resistance and $R_N=1/\sigma_N$. The Lorenz ratio is then predicted to decrease from $1$ in the normal state to $1/4$ deep in the Bose metal, $R_{\rm sat}\ll R_N$, with an interpolation fixed by the measured ratio $R_{\rm sat}/R_N$ and no adjustable parameter. If the fermions are fully gapped, $\sigma_N\to0$ and $L=L_0/4$. This is to be contrasted with $L/L_0\to1$ for a disordered Fermi liquid, and with $L/L_0\approx0.71\,\rho/\rho_{SE}$ for the quantum-critical metallic state of fermions scattering from the same fluctuations \cite{MaebashiVarma2025}. In an experiment the phonon contribution to the thermal conductivity has to be separated.

 We will show next that despite the particle-hole asymmetry the Hall effect and the Nernst effect are zero.

\section{Zero Hall effect and Nernst effect}
As described in summarizing the solution of the pure quantum xy model coupled with fermions, the velocity field on the links decomposes into longitudinal and transverse components. 
Warps belong to the longitudinal temporal sector, whereas vortices belong to the transverse spatial sector \cite{AjiVarma2009,HouVarma2016}.  A static perpendicular magnetic field is represented by a transverse vector potential and couples orbitally to spatial circulation.  Thus its direct topological coupling is to $\rho_v$, not to $\rho_w$.

There are no low-energy vortices in the BM state.  Disorder makes a warp contribute to a fluctuating bond current and gives the finite $\Gamma_J$ in Eq.~\eqref{eq:Gamma}; however, a scalar disorder supplies neither an oriented area nor a transverse velocity.  It therefore does not convert the warp vertex into a linear-in-$B$ orbital vertex; there is no Lorentz force on the warps. Then
\begin{equation}
\left.\frac{\partial\sigma_{xy}^{w}}{\partial B}\right|_{B=0}=0.
\label{eq:hall-zero}
\end{equation}

The same absence of Lorentz force eliminates the leading transverse thermoelectric vertex:
\begin{equation}
\left.\frac{\partial\alpha_{xy}^{\rm th,w}}{\partial B}\right|_{B=0}=0,
\label{eq:alphaxy-zero}
\end{equation}
to leading order. Combining Eqs.~\eqref{eq:hall-zero} and \eqref{eq:alphaxy-zero} with the usual open-circuit Nernst relation gives $\nu_w=0$ at linear order in $B$.
This is stronger than the appeal to a Sondheimer cancellation.  No proportionality
$\hat\alpha^{\rm th}=S\hat\sigma$ need be assumed; both transverse coefficients vanish separately because the required linear magnetic coupling is absent.

The conclusions about Hall and Nernst follow from the absence of a transverse orbital vertex, not from charge-conjugation symmetry.  Particle--hole asymmetry changes the relative weights of positive- and negative-frequency or positive- and negative-warp processes, but it does not provide the missing spatial curl.  This is the principal difference from conventional Gaussian TDGL fluctuations.  Such fluctuations, fermions and vortices disperse in space.  Their orbital motion produces Hall and Nernst transport.  The warp-only theory has no corresponding mobile orbital degree of freedom.

\section{Connection with Experiments and related Matters}

We have shown in this paper that the generalized quantum xy model has a phase which with increasing quenched disorder passes at $T \to 0$ from a superconductor to a Bose metal towards an insulator. The Bose metal region of the phase diagram is the conversion of  
a fragile superconductor to a metal with very low  resistivity for infinitesimal disorder, i.e.\ for $\gamma \ll 1$. Given the finite frequency corrections calculated in the paper, it retains a temperature independent resistivity. The other remarkable properties are that the Nernst effect and Hall effect $\to 0$ in this regime, and optical conductivity shows no orbital coupling to magnetic fields. There is no conservation law for the range of frequencies over which the Bose metal behavior is obtained in experiments \cite{WangArmitage2018} as a function of  the magnetic field applied to tune to the range of the Bose metal. We predict lack of conservation also on varying the disorder density. The thermopower is predicted to show the criticality through its $T \ln T$ dependence, with a coefficient which does not depend on the current relaxation rate and is therefore the same in samples with different values of its constant resistance. The Lorenz ratio is predicted to fall from the Sommerfeld value $L_0$ in the normal state to $L_0/4$ deep in the Bose metal. Such results are all consequences of the Planckian form of the fluctuations.

Since all the unusual properties are shown to be due to the fluctuation spectra, whose real part is $\propto \ln T$, the Bose metal  is truly a quantum-critical phase. It is interesting that the same fluctuations which drive the phenomena here also determine the linear in $T$ resistivity in the quantum-critical region of a variety of critical points in systems with  a Fermi surface, which may be mapped to the generalized xy model. These include the cuprates near their loop-current critical point \cite{AjiVarma2007,Varma2020RMP}, a variety of antiferromagnetic critical points \cite{Varma2015AFM,VarmaZhuSchroeder2015} as well as anisotropic ferromagnetic critical points \cite{VarmaGannon2018,Wu2014}. It is conceivable that other quantum-critical systems such as the quantum Hall effects \cite{KivelsonLeeZhang1992,KumarNosovRaghu2022} may be connected to the same form of fluctuations.  

The present theory needs extension to the case that for a given density of impurities, the transitions between the three phases are obtained in experiments by applying a magnetic field. We also hope to present quantitative comparison with experiments in the future.

Independently, quantum Monte-Carlo calculations on the quantum xy model with disorder are being carried out and will be reported later. 
A principal result already obtained is that on a model with local in space but compact in time coupling replacing $S_1$ with a random coefficient, the results of the glassy distribution assumed here are realized for the correlation function in an appropriate range of parameters.

\section{Appendices}

{\bf Appendix 1: Calculation of the triangular vertex in the Aslamazov-Larkin diagram for finite superconducting gap}\\

The purpose of this Appendix is to obtain the leading small-$q$, small-$\omega$ form of the AL triangular fermionic vertex in the dirty limit. The important conclusion is that the vertex is finite even when the infrared superfluid stiffness vanishes; it is a local vertex controlled by virtual states at energies of order $\Delta$.

We consider a system with a finite pairing amplitude $\Delta$, but without  a  Meissner stiffness. The low-energy fluctuations of interest are phase fluctuations. The fermionic quasiparticles are fully gapped, so for
\be
T,\ |\Omega|,\ |\omega|,\ Dq^2 \ll \Delta
\ee
all fermionic intermediate states entering the current vertex are virtual. The object required for an AL  conductivity calculation is the irreducible three-leg vertex coupling two phase-fluctuation fields to an external vector potential as in Fig.~\ref{Fig:AL}.

A small phase fluctuation is
\be
\Delta e^{i\theta}\simeq \Delta+i\Delta\theta.
\ee

{\bf Appendix 1.1: Structure of the dirty triangular vertex}

Let the external electromagnetic field carry four-momentum $K=({\bf k},i\omega_m)$, and let the incoming fluctuating pair field carry $Q=({\bf q},i\Omega_n)$. The microscopic triangle has the schematic form
\be
M_i(Q,K)=eT\sum_{\epsilon_n}\int_{\bf{p}}
 v_i\,\mathrm{Tr}
\left[
G(P)\tau_2 G(P+Q)\tau_2 G(P+Q+K)
\right]
+\text{impurity ladders}.
\label{triangle}
\ee
The impurity ladders are essential in the dirty limit: they turn the ballistic velocity structure into the diffusive coefficient $D$.
At $Q=K=0$ the triangle vanishes by inversion symmetry because it contains a single factor $v_i$. The leading nonzero term is therefore linear in the pair momentum. Expanding one of the shifted propagators,
\be
G({\bf p}+{\bf q},i\epsilon_n+i\Omega_n)
=G({\bf p},i\epsilon_n+i\Omega_n)
+ (v\cdot{\bf q})\,G\tau_3G+\cdots,
\ee
generates a second velocity. Angular averaging together with the impurity ladder gives
\be
\tau\langle v_i v_j\rangle =D\,\delta_{ij}.
\ee
 Hence the leading vertex is necessarily proportional to $q_i$.

The remaining Nambu trace and integration over $\xi_{\bf{p}}$ reduce the coefficient of the spatial-gradient term for the field $\eta_2$ to
\be
b_\Delta
=\pi \nu_F D\,T\sum_{\epsilon_n}
\frac{1}{\epsilon_n^2+\Delta^2},
\label{bdelta_sum}
\ee
where $\nu_F$ is the single-spin density of states at the Fermi level. The Matsubara sum is elementary,
\be
T\sum_{\epsilon_n}\frac{1}{\epsilon_n^2+\Delta^2}
=\frac{1}{2\Delta}\tanh\frac{\Delta}{2T},
\ee
so that
\be
 b_\Delta=
\frac{\pi\nu_F D}{2\Delta}
\tanh\frac{\Delta}{2T}.
\label{bdelta}
\ee
The appearance of $1/\Delta$ is due to low-energy vertex being generated by virtual fermionic excitations with energy denominators of order $2\Delta$.\\

{\bf Appendix 1.2: Electromagnetic vertex}\\

Gauge invariance promotes the spatial gradient of a charge-$2e$ pair field to a covariant gradient. For the $\eta_2$ normalization, the quadratic gradient term may be written schematically as
\be
S_{\rm grad}=b_\Delta\int d^dx\,
\left|\left(\bm\nabla-2ie\bm A\right)\eta_2\right|^2.
\ee
Expanding to first order in $\bm A$ gives the three-leg vertex. With incoming and outgoing pair momenta $Q$ and $Q+K$,
\be
M_i^E(Q,K)=2e\,b_\Delta(2q_i+k_i).
\label{ME_general}
\ee
For the conductivity limit, in which the external field momentum is ultimately taken to zero,
\be
M_i^E(Q)=M_\Delta q_i,
\ee
with
\be
M_\Delta=4e b_\Delta
=\frac{2\pi e\nu_F D}{\Delta}
\tanh\frac{\Delta}{2T}.
\label{Mdelta}
\ee
Using the normal-state Drude conductivity
\be
\sigma_N=2e^2\nu_F D,
\ee
this can equivalently be written
\be
M_\Delta=
\frac{\pi\sigma_N}{e\Delta}
\tanh\frac{\Delta}{2T}.
\ee
At $T\ll\Delta$,
\be
M_\Delta\simeq\frac{2\pi e\nu_F D}{\Delta}.
\ee

The normalization of the fluctuating field matters. If the low-energy field is taken to be the dimensionless phase $\theta$ rather than $\eta_2=\Delta\theta$, then each phase leg contributes a factor $\Delta$, and therefore
\be
M_i^{E,\theta}(Q)=\Delta^2 M_i^{E,\eta_2}(Q)
\sim 2\pi e\nu_F D\Delta\,q_i.
\ee
The two forms are physically identical; they simply correspond to different normalizations of the bosonic propagator.

{\bf Appendix 1.3: Small-frequency dependence}

Because the fermionic spectrum is fully gapped, the irreducible triangle has no low-energy branch cut at $T=0$ for $|\omega|<2\Delta$. It is therefore analytic in the external frequency. In a time-reversal- and particle-hole-symmetric problem the electrical vertex has the expansion
\be
M_i^E(Q,\omega)=M_\Delta q_i
\left[
1+O\left(\frac{\omega^2}{\Delta^2},\frac{Dq^2}{\Delta}\right)
\right].
\label{MEfreq}
\ee
Thus the electrical vertex itself does not carry a factor of $\omega$. At finite but low temperature, dissipative corrections from real quasiparticles are exponentially small, of order $e^{-\Delta/T}$.\\

{\bf Appendix 1.4: Heat-current vertex}\\

For thermoelectric transport one of the electromagnetic vertices is replaced by a heat-current vertex. The heat vertex differs in an essential way: it carries the energy transported by the fluctuating pair. The energy-current Ward identity gives, to leading order in the external frequency,
\be
M_i^Q(Q,K)
=\frac{i\Omega_n+i\omega_m/2}{2e}\,
M_i^E(Q,K).
\label{heatward}
\ee
Hence, in the conductivity limit ${\bf k}\to0$,
\be
M_i^Q(Q,K)
\simeq
 i\left(\Omega_n+\frac{\omega_m}{2}\right)
\frac{\pi\nu_F D}{\Delta}
\tanh\frac{\Delta}{2T}\,q_i.
\label{MQ}
\ee
At $T\ll\Delta$ and in the dc limit,
\be
M_i^Q(Q)
\simeq
 i\Omega_n\frac{\pi\nu_F D}{\Delta}\,q_i.
\ee
Thus the factor linear in frequency required in the thermopower calculation belongs to the heat-current vertex.

{\bf Appendix 1.5: Interpretation for a Bose metal phase}

The coefficient $M_\Delta$ calculated above is an {\it irreducible local fermionic vertex}. It requires a finite pairing amplitude and gapped virtual fermions, but not a nonzero infrared helicity modulus. Thus one may consistently have
\be
\Delta\neq0,\qquad M_\Delta\neq0,
\qquad \rho_s^{\rm IR}=0.
\ee
The last condition expresses the absence of the Meissner effect in the anomalous metal. Phase disorder or proliferated topological excitations can drive the long-distance stiffness to zero while leaving the short-distance pair-current vertex finite.

For an Aslamazov--Larkin-type calculation in such a phase, the appropriate low-energy vertices are therefore
\be
M_E(Q)\simeq
\frac{2\pi e\nu_F D}{\Delta}\,q,
\qquad
M_Q(Q)\simeq
 i\Omega\frac{\pi\nu_F D}{\Delta}\,q,
\ee
for the $\eta_2=\Delta\theta$ normalization at $T\ll\Delta$. These vertices can be combined with the appropriate phase/warp propagators without identifying $M_\Delta$ with a macroscopic superfluid density.\\

{\bf Appendix 2: Fixed points and flows with Glassy distribution}\\

Let us first consider the flow when disorder is as specified by Eq. (\ref{glassy}). Then 
all $Q_{\ell} = Q_0$ in Eq. (\ref{eq:final_coupled_rg}). In this case, one can go a long way analytically in obtaining the fixed points and the flows. The equation for $\alpha$  transparently describes through the competition between the $y_w^2$ term from screening  and the $y_w^4$ term, leading to a region of parameters in which $y^* > 0$, and $\alpha^* =1$.

As already defined,
$u_*\equiv\gamma (y^*_{w})^2$ and $A \equiv CQ_0$. There is an invariant line  with $\frac{d\alpha}{d\ell}=0$, such that to have nonzero $y_w^*$ requires $\alpha_*=1$ and
\begin{equation}
2(1+u_*^2)=Au_*,\qquad
u_\pm=\frac{A\pm\sqrt{A^2-16}}4,\qquad
 y_{w,\pm}^2=\frac{u_\pm}{\gamma}.
\label{eq:fixed}
\end{equation}
 For $A>4$, $0<u_-<1<u_+$ and $u_-u_+=1$. The Jacobian is
\begin{equation}
M_*=
\begin{pmatrix}-2u_*/\gamma & [A F'(u_*)-2]/\gamma\\-2u_*&0\end{pmatrix},\quad
\det M_*=\frac{4u_*}{\gamma}\frac{1-u_*^2}{1+u_*^2}.
\end{equation}
Hence $u_-$ is attractive and $u_+$ is a saddle. They merge at the nonhyperbolic endpoint $A=4$ i.e. one of the eigenvalues has a $0$ real part or lies on the imaginary axis; for all finite $A$, $u{_*} \ne 0$.   For $A\gg1$, $u_-\simeq2/A$ and $y_{w,-}^2\simeq2/(A\gamma)$.

For each specified $(A,\gamma)$, a BM basin is the set of initial points attracted to $(1,u_-)$. On the $\alpha_0>1$ side, its lower boundary is the separatrix reaching $(1,0)$; its upper boundary is the stable manifold reaching the saddle $(1,u_+)$. Eliminating the RG scale gives the boundary equation
\begin{equation}
\frac{du}{d\alpha}=\frac{2\gamma(1-\alpha)}{-2\alpha+A u/(1+u^2)}.
\label{eq:separatrix}
\end{equation}
For the lower branch, write $\epsilon=\alpha-1>0$ near the origin. Its asymptotic initial condition is
\begin{equation}
u_{\rm low}(1+\epsilon)=\frac{\gamma}{2}\epsilon^2+O(\epsilon^3),\qquad
y_{w0,\rm low}\simeq\frac{\alpha_0-1}{\sqrt2}\quad(\alpha_0\downarrow1).
\label{eq:lower}
\end{equation}
For the upper branch, diagonalize $M_+$ and choose its eigenvector $v_s=(v_\alpha,v_u)$ with negative eigenvalue. Start on the $\alpha>1$ stable branch at
\begin{equation}
\alpha=1+\epsilon,\qquad u=u_++(v_u/v_\alpha)\epsilon+O(\epsilon^2),
\label{eq:upper}
\end{equation}
and integrate Eq.~(\ref{eq:separatrix}) to the desired $\alpha_0$. The criterion for BM for $\alpha_0>1$ is
\begin{equation}
\sqrt{u_{\rm low}(\alpha_0;A,\gamma)/\gamma}< y_{w0}<
\sqrt{u_{\rm up}(\alpha_0;A,\gamma)/\gamma}.
\label{eq:basin}
\end{equation}
These two boundaries are basin separatrices. Very large bare $y_w$ leaves the perturbatively controlled regime, as it runs to strong coupling $y_w > 1$. 

The boundaries of the BM phase have been determined numerically. Some flows illustrating the principal parameters for the BM phase and the flows to it or to $y_w \to 0$ or to strong coupling are shown in Fig. (\ref{fig:Flow}), which are consistent with the above calculations. 
 The phase diagram from the flows varying with the initial parameters and disorder is shown in Fig. (\ref{fig:PhDia_glassy}), which are consistent with the above discussion. Its caption describes the results.\\
 
 {\bf Appendix 3: Rate of generation of Warps with and without disorder}\\

We know that the rate of current generation depends on the production rate of warps, which at scale $\ell$ depends on having a warp-anti-warp pair
annihilating
\begin{equation}
 W_0(\ell)
 =c_w\frac{y_w^2(\ell)}{\tau_ce^\ell},
 \label{eq:W0result}
\end{equation}
and the current relaxation rate is
\begin{equation}
\Gamma_J(\ell)=c_J(\ell)W_0(\ell).
 \label{eq:Gammaresult}
\end{equation}
Here $y_w(\ell)$ is the running dimensionless warp fugacity, $\tau_ce^\ell$ is the running temporal cutoff, $W_0$ is the rate of long-time transport-active warp events, and $c_J$ is the dimensionless current loss per event.  For Gaussian stiffness disorder we have derived in Sec.~\ref{subsec:al-transport-ladder} through the Aslamazov-Larkin integral equation that
\begin{equation}
 c_J=1-e^{-g_\rho^2}.
 \label{eq:Gaussianresult}
\end{equation}

{\bf Appendix 3.1: Warp-pair rate from the Coulomb-gas expansion}

At a fixed spatial coarse-graining cell, the warp part of the partition function has the form
\begin{equation}
 Z_w=\sum_{N_+,N_-}
 \frac{y_w^{N_++N_-}}{N_+!N_-!}
 \prod_i\int\frac{\dd\tau_i}{\tau_c}\,
 \exp[-S_{\rm int}(\{q_i,{\bf r}_i,\tau_i\})].
 \label{eq:Zw}
\end{equation}
The interaction appearing here is the warp part of the topological Coulomb-gas
action.  With numerical normalization factors absorbed into its couplings, it
may be written as
\be
 S_{\rm int}
 ={}&-\alpha
 \sum_{i<j}q_iq_j\,
 \delta_{{\bf r}_i,{\bf r}_j}
 \ln\!\left[
 \frac{\sqrt{(\tau_i-\tau_j)^2+\tau_c^2}}{\tau_c}
 \right]
 +S'_w.
 \label{eq:Sint}
\ee
The first term is local in space and logarithmic in time.  For an opposite
pair, $q_iq_j=-1$, its action grows logarithmically with temporal separation,
which binds the pair when the dissipation is sufficiently large.  The term
$S'_w$ is the subleading mixed space--time interaction. In the locally
critical warp limit, $\dd\ell_r/\dd\ell_\tau\to0$, $S'_w$ is irrelevant to the
leading temporal pair counting, although it controls crossover between the
warp and vortex sectors.  The warp core action
$E_w\sum_iq_i^2$ has already been absorbed into the fugacity
$y_w\propto e^{-E_w}$ and is therefore not included separately in
$S_{\rm int}$.  Since the vortices are frozen in the calculation below, their
Coulomb-gas action is also omitted.

The warp charges obey temporal neutrality,
\begin{equation}
 \sum_iq_i=0.
\end{equation}
The lowest non-vanishing configuration therefore contains one positive and one negative warp.  Its weight begins at $y_w^2$.

At temporal RG scale $\ell$, define
\begin{equation}
 \tau(\ell)=\tau_ce^\ell.
 \label{eq:runningcutoff}
\end{equation}
For a warp--antiwarp pair, introduce its center time $\tau_0$ and separation $s$,
\begin{equation}
 \tau_\pm=\tau_0\pm\frac{s}{2}.
\end{equation}
Apart from an inessential numerical Jacobian, the measure is
\begin{equation}
 \frac{\dd\tau_+\dd\tau_-}{\tau^2(\ell)}
 =\frac{\dd\tau_0}{\tau(\ell)}
  \frac{\dd s}{\tau(\ell)}.
\end{equation}
The infinitesimal RG shell contains separations
\begin{equation}
 \tau(\ell)<s<\tau(\ell)e^{\dd\ell}.
\end{equation}
Because $s\simeq\tau(\ell)$ within this shell,
\begin{equation}
 \frac{\dd s}{\tau(\ell)}
 \simeq\frac{\dd s}{s}=\dd\ell.
\end{equation}
For a total observation time $\tau$, the shell contribution is therefore
\begin{equation}
 \delta\ln Z_w
 =c_wy_w^2(\ell)
 \frac{\tau}{\tau(\ell)}\dd\ell.
 \label{eq:dlnZ}
\end{equation}
The coefficient $c_w$ absorbs the short-distance pair interaction, core factors, and the convention for counting the two members of a pair.

Equation~\eqref{eq:dlnZ} gives the number of pair events generated per logarithmic shell,
\begin{equation}
 \frac{\dd N_{\rm pair}}{\tau\dd\ell}
 =c_w\frac{y_w^2(\ell)}{\tau(\ell)}.
\end{equation}
Defining this shell rate as $W_0(\ell)$ gives
\begin{equation}
 W_0(\ell)=c_w\frac{y_w^2(\ell)}{\tau_ce^\ell}.
 \label{eq:W0}
\end{equation}

{\it Acknowledgements:} CMV wishes to acknowledge discussion of experiments with Peter Armitage, Aharon Kapitulnik, Sri Raghu and Jian Wang, and Chao Yang. HWL is grateful for continuous discussions with Jian Wang, Yi Liu, Chao Yang and Dong Qiu on related experiments. A. L. acknowledges support by NSF Grant No. DMR-2452658 and H. I. Romnes Faculty Fellowship provided by the University of Wisconsin-Madison Office of the Vice Chancellor for Research and Graduate Education with funding from the Wisconsin Alumni Research Foundation. This work was performed in part  at the Aspen Center for Physics, which is supported by National Science Foundation grant PHY-2210452 (A. L. and C. V.). HWL acknowledges support by the National Key Research and Development Program of China (Grant No. 2024YFA1409001) and the National Natural Science Foundation of China (Grant No. 12374037).

\end{document}